\pdfoutput=1
\documentclass[11pt]{article}
\usepackage{graphicx} \usepackage[english]{babel}
\usepackage[margin=1in]{geometry}
\usepackage{tocloft}

\def\comments{0}
\def\anonymous{0}

\ifnum\comments=1
    \newcommand{\xingjian}[1]{{\color{blue}(\textbf{Xingjian}: #1)}}
    \newcommand{\zihan}[1]{{\color{purple}(\textbf{Zihan}: #1)}}
    \newcommand{\boyang}[1]{{\color{purple}(\textbf{Boyang}: #1)}}
    \newcommand{\matthew}[1]{{\color{violet}(\textbf{Matthew}: #1)}}
    
\else
    \newcommand{\xingjian}[1]{}
    \newcommand{\zihan}[1]{}
    \newcommand{\boyang}[1]{}
    \newcommand{\matthew}[1]{}
\fi

\title{\Large The complexity of classical shadows and minimal quantum cryptography}
\ifnum\anonymous=1
\author{}
\else
\author{
    \begin{tabular}[t]{c}Bruno Cavalar\\ \small University of Oxford\end{tabular}
    \quad
    \begin{tabular}[t]{c}Boyang Chen\\ \small Tsinghua University\end{tabular}
\begin{tabular}[t]{c}Matthew Gray\\ \small San Francisco State University\end{tabular}
    \quad
    \begin{tabular}[t]{c}Zhengfeng Ji\\ \small Tsinghua University\end{tabular}
}
\fi
\date{}

\usepackage[colorlinks=true,
  citecolor=blue,
]{hyperref}

\usepackage{amsmath, amsfonts, amssymb, mathtools,amscd,dsfont}

\usepackage{amsthm}
\usepackage{algorithm}
\usepackage{algpseudocode}

\usepackage{tablefootnote}

\usepackage{fancyhdr}
\usepackage{lmodern}
\usepackage[T1]{fontenc}
\usepackage[utf8]{inputenc}

\usepackage{arydshln} \usepackage{url}
\usepackage{ifthen}
\usepackage{bm}
\usepackage{multirow}
\usepackage{threeparttable}
\usepackage{comment}
\usepackage{braket}
\usepackage{framed}
\usepackage[capitalise,noabbrev]{cleveref}
\usepackage[absolute]{textpos}
\usepackage{everypage}

\newtheoremstyle{thicktheorem}{\topsep}
{\topsep}
{\itshape}{}{\bfseries}{.}
{ }{\thmname{#1}\thmnumber{ #2}\thmnote{ (#3)}}

\newtheoremstyle{remark}{\topsep}
{\topsep}
	{}{}{}{.}{ }{\textit{\thmname{#1}}\thmnumber{ #2}\thmnote{ (#3)}}

	\theoremstyle{thicktheorem}
	\newtheorem{theorem}{Theorem}[section]
	\newtheorem{lemma}[theorem]{Lemma}
        
	\newtheorem{corollary}[theorem]{Corollary}
	\newtheorem{proposition}[theorem]{Proposition}
	\newtheorem{definition}[theorem]{Definition}

	\theoremstyle{remark}
	\newtheorem{claim}[theorem]{Claim}
	\newtheorem{remark}[theorem]{Remark}

	\crefname{theorem}{Theorem}{Theorems}
    \crefname{proposition}{proposition}{propositions}
    \Crefname{proposition}{Proposition}{Propositions}
    \crefname{remark}{remark}{remark}
    \Crefname{remark}{Remark}{Remark}
	\crefname{assumption}{Assumption}{Assumptions}
	\crefname{construction}{Construction}{Constructions}
	\crefname{corollary}{Corollary}{Corollaries}
	\crefname{conjecture}{Conjecture}{Conjectures}
	\crefname{definition}{Definition}{Definitions}
	\crefname{example}{Example}{Examples}
	\crefname{experiment}{Experiment}{Experiments}
	\crefname{counterexample}{Counterexample}{Counterexamples}
	\crefname{lemma}{Lemma}{Lemmata}
	\crefname{observation}{Observation}{Observations}
	\crefname{proposition}{Proposition}{Propositions}
	\crefname{remark}{Remark}{Remarks}
	\crefname{claim}{Claim}{Claims}
	\crefname{fact}{Fact}{Facts}
	\crefname{note}{Note}{Notes}

\usepackage{svg}
\usepackage{tikz}
\usetikzlibrary{arrows.meta, positioning, calc}

\definecolor{myred}{rgb}{0.64, 0.0, 0.0}
\hypersetup{
  colorlinks=true,
  urlcolor=myred,
  linkcolor=myred,
  menucolor=myred,
  citecolor=myred,
  pdfborder= 0 0 0
}

 \def\commentanonymous{0}

\ifnum\commentanonymous=1
\newcommand{\bnote}[1]{\noindent \textcolor{myred}{(\textbf{Bruno:} #1\noindent)}}
\newcommand{\mnote}[1]{\noindent \textcolor{violet}{(\textbf{Matthew:} #1\noindent)}}
\newcommand{\anote}[1]{\noindent \textcolor{red}{(\textbf{Andrea:} #1\noindent)}}
\newcommand{\znote}[1]{\noindent \textcolor{cyan}{(\textbf{Zhengfeng:} #1\noindent)}}
\newcommand{\cnote}[1]{\noindent \textcolor{orange}{(\textbf{Boyang:} #1\noindent)}}
\else
\newcommand{\mor}[1]{}
\newcommand{\mnote}[1]{}
\newcommand{\bnote}[1]{}
\newcommand{\anote}[1]{}
\newcommand{\znote}[1]{}
\newcommand{\cnote}[1]{}
\fi

\def\Exp{\mathop{{}\mathbb{E}}}

\makeatletter
\newcommand\ketbra[2][]{\def\ketbra@firstarg{#1}\def\ketbra@secondarg{#2}\ifx\ketbra@firstarg\empty \left\lvert\ketbra@secondarg\middle\rangle \! \middle\langle \ketbra@secondarg\right\rvert \else \left\lvert\ketbra@firstarg\middle\rangle \! \middle\langle\ketbra@secondarg\right\rvert \fi }
\makeatother

\makeatletter
\def\metadef#1#2{\def\metadef@iter##1{\ifx##1;\else \expandafter\newcommand\csname#1\endcsname{#2}\expandafter\metadef@iter\fi}\expandafter\metadef@iter }
\makeatother

\metadef{vec#1}{\mathbf #1}abcdefghijklmnopqrstuvwxyz;

\metadef{ten#1}{\mathbf #1}ABCDEFGHIJKLMNOPQRSTUVWXYZ;

\metadef{mat#1}{\mathbf #1}ABCDEFGHIJKLMNOPQRSTUVWXYZ;

\metadef{frak#1}{\mathfrak #1}ABCDEFGHIJKLMNOPQRSTUVWXYZ;

\metadef{c#1}{\mathcal #1}ABCDEFGHIJKLMNOPQRSTUVWXYZ;

\metadef{s#1}{\mathsf #1}ABCDEFGHIJKLMNOPQRSTUVWXYZ;

\numberwithin{theorem}{section}

\newtheorem*{theorem*}{Theorem}

\DeclareMathOperator{\Gen}{Gen}

\newcommand{\eps}{\varepsilon}
\newcommand{\poly}{\mathsf{poly}}
\newcommand{\negl}{\mathsf{negl}}
\newcommand{\zo}{\{0, 1\}}

\newcommand{\E}{\mathop{\mathbb{E}}}

\newcommand{\abs}[1]{\left|#1\right|}

\DeclarePairedDelimiter\norm{\|}{\|}

\newcommand{\setbrac}[1]{\left\{#1\right\}}
\newcommand{\blt}{\setbrac{0,1}}

\newcommand{\bbn}{{\mathbb N}}

\makeatletter
\newcommand\ExpOwsg[4][]{\def\ExpOwsg@firstarg{#1}\ifx\ExpOwsg@firstarg\empty \mathsf{Exp}_{#2,#3}(#4)
  \else \mathsf{Exp}_{#2,#3,#1}(#4)
  \fi }
\makeatother

\newcommand{\TD}{\operatorname{TD\/}}
\def\Exp{\mathop{{}\mathbb{E}}}

\newcommand{\OWP}{\mathsf{OWPuzz}}
\newcommand{\EFI}{\mathsf{EFI}}

\newcommand{\OnePRS}{\mathsf{1PRS}}

\newcommand{\Ext}{\mathsf{Ext}}
\newcommand{\K}{\mathsf{K}}

\newcommand{\Kshd}{\mathsf{K}_{\mathsf{shadow}}^{\otimes t}}
\newcommand{\ShadowGen}{\mathsf{ShadowGen}}

\newcommand{\GapK}{\mathsf{GapK}}

\newcommand{\Knet}{\mathsf{K}_{\mathsf{net}}}

\newcommand{\GapH}{\mathsf{GapH}}

\newcommand{\flws}{\sim}

\newcommand{\bit}{\{0,1\}}

\newcommand{\la}{\leftarrow}

\renewcommand{\set}[1]{\left\{#1\right\}}

\newcommand{\rank}{\operatorname{rank}}

\newcommand{\Hbar}{\underline{\mathsf{H}}}
\newcommand{\setft}[1]{\mathrm{#1}} \newcommand{\Lin}{\setft{L}} \newcommand{\Pos}{\setft{P}} \DeclareMathOperator{\Tr}{Tr} \newcommand{\Density}{\setft{D}} \newcommand{\SemiD}{\setft{D}_{\le}}
\newcommand{\low}{\mathrm{low}}
\newcommand{\high}{\mathrm{high}}

\renewcommand{\H}{\mathcal{H}}
\newcommand{\udm}{\mu}

\newcommand{\appendixintro}[1]{
    \refstepcounter{section}
  \setcounter{subsection}{0}
  \setcounter{subsubsection}{0}}

\begin{document}

\maketitle

\begin{abstract}
    We characterize the existence of i.o.-EFI pairs by the infinitely-often \emph{weak} hardness
    of a meta-complexity problem over \emph{uniformly} samplable distributions.
    This partially solves an open question of~\cite{DBLP:journals/eccc/CavalarCCGHJ025}, who obtained
    a characterization 
    with \emph{strong} hardness
    holding only over \emph{non-uniformly} samplable distributions. 
Along the way, we also introduce a
    new state complexity measure 
(\emph{shadow complexity})
    that measures the typical mutual algorithmic information between a
    quantum state and its classical shadows.
    This may be of independent interest.
\end{abstract}

{
\vspace{1em}
\setlength{\cftbeforesecskip}{0pt}
\renewcommand\cftsecfont{\large}
\renewcommand{\cftsecpagefont}{\normalfont}
\renewcommand{\cftsecleader}{\cftdotfill{\cftdotsep}}
\setcounter{tocdepth}{1}
\tableofcontents
}
\thispagestyle{empty}

\setcounter{page}{1}
\section{Introduction}

\paragraph{Motivation.}

An important question at the foundations of cryptography
is to 
obtain robust complexity-theoretic assumptions
for cryptography.
Ideally, such an assumption should be \emph{minimal}:
it should assume no more than what is sufficient 
to obtain cryptography.
The search for such minimal assumptions has led to
a successful recent line of work,
which obtained complexity-theoretic \emph{characterizations}
of several
primitives
~\cite{
DBLP:conf/focs/Hirahara18,
liu2020one, 
ilango2021hardness, 
DBLP:conf/stoc/LiuP21,
C:LiuPas21,
DBLP:conf/coco/RenS21,
DBLP:conf/stoc/HuangIR23,
DBLP:conf/tcc/HiraharaLO24,
DBLP:conf/focs/BallLMP23,
DBLP:conf/crypto/LiuMP25,
DBLP:conf/tcc/MazorPS25}.
Such results have the benefit of giving constructions of primitives
based on minimal complexity-theoretic hardness,
as well as giving insight into
how believable the existence of a primitive is based on the strength
of the complexity-theoretic hypothesis that characterizes it.

At the heart of these new characterizations is \emph{meta-complexity}.
Roughly speaking, a meta-complexity problem in our context
is concerned with the ``complexity'' of estimating the ``complexity'' of a given input according
to some predefined measure.
Paradigmatic examples of such measures are the
\emph{Kolmogorov complexity} and
minimum circuit size of a truth-table.
Kolmogorov complexity $\K(x)$ can be informally defined
as the minimum length of a program (Turing machine)
that outputs $x$.
One can also define a ``time-bounded'' variant $\K^t(x)$
which asks the program to terminate in at most $t$ steps.
The average-case hardness of estimating these measures was shown to characterize
\emph{one-way functions} (OWFs) in
\cite{ilango2021hardness} and \cite{liu2020one},
respectively.
In the \emph{quantum} setting,
three concurrent works characterized \emph{one-way puzzles} (OWPuzz)
by the \emph{quantum} average-case hardness of estimating $\K(x)$
when $x$ is sampled by a quantum polynomial-time (QPT)
samplable
distribution~\cite{DBLP:conf/eurocrypt/CavalarGGH25,DBLP:conf/crypto/HirokaM25,STOC:KhuTom25}.

Despite the centrality of one-way puzzles in the quantum computation,
classical communication (QCCC) setting,
one-way puzzles are not known to be minimal.
Indeed, one-way puzzles imply \emph{quantum bit
commitments}~\cite{khurana2024commitments,chung2024central}
but the converse is not known.
The equivalence class of primitives widely considered to be minimal
has been called by some
\emph{NanoCrypt}~\cite{DBLP:journals/iacr/GoldinMMY24} or
\emph{Entanglementia}~\cite{DBLP:conf/eurocrypt/BostanciCN25},
and includes quantum bit commitments and
\emph{EFI pairs}. 
These
have also been recently characterized by
the hardness of estimating a measure of \emph{state complexity}~\cite{DBLP:journals/eccc/CavalarCCGHJ025} over a samplable distribution of states.
This means that an efficient algorithm that can estimate this measure
would rule out essentially all of quantum cryptography.

The characterization of~\cite{DBLP:journals/eccc/CavalarCCGHJ025} mainly employs a notion of state
complexity
due to Gács~\cite{gacs2001quantum},
which roughly
measures the overlap of a state $\ket{\psi}$
with a ``universal mixed state'' $\mu$.
This mixed state $\mu$ is generated by sampling a random program,
feeding it into a fixed universal Turing machine,
and outputting the state encoded by the resulting binary string
(under a fixed natural encoding).
The resulting complexity measure $\Hbar(\ket{\psi})$ is defined as
$-\log\bra{\psi} \mu \ket{\psi}$,
and the computational problem characterizing EFI pairs
is denoted by $\GapH$:
the problem of distinguishing between states of low and high $\Hbar$,
given a single copy of the state.

This notion of $\Hbar$ complexity generalizes the definition of Kolmogorov
complexity first introduced by Solomonoff \cite{solomonoff1960preliminary,
Solomonoff1964_1, Solomonoff1964_2} in the context of universal inductive
learning. This definition (the surprisal relative to the universal
distribution) is the most natural definition to use when looking at the
amount of information that actors (for example learners, verifiers,
distinguishers) can extract from a string. This use has been maintained
even when the definitions of Kolmogorov complexity are shattered by the
introduction of resource bounds; in particular, its time-bounded variants
have seen use in characterizing the hardness of learning
\cite{FOCS:HirNan23} and verification \cite{CGG+26}. 
In~\cite{DBLP:journals/eccc/CavalarCCGHJ025}, the authors 
characterize the existence of EFI
by leveraging the ways this
notion captures the amount of entropy that a distribution contains from the
perspective of even inefficient distinguishers.

The result of \cite{DBLP:journals/eccc/CavalarCCGHJ025} has two drawbacks.
First, their algorithm for solving $\GapH$ (assuming EFI pairs do not exist) only
gets some non-trivial advantage rather than consistently being able to
determine the complexity of a state. In the language of the
characterization, this is characterizing EFI by the \emph{strong hardness}
of $\GapH$ rather than its weak hardness. Previous meta-complexity
characterizations (implicitly or explicitly) managed to show that strong
meta-complexity hardness, weak meta-complexity hardness, and the existence
of cryptography were all equivalent \cite{ilango2021hardness,
DBLP:conf/eurocrypt/CavalarGGH25}, though
\cite{DBLP:conf/eurocrypt/CavalarGGH25} was only able to show this
equivalence for strong hardness over non-uniform distributions. Second,
their characterization concerns only the hardness of $\GapH$ over
\emph{non-uniformly} samplable distributions. This is somewhat conceptually
unsatisfying and was specifically mentioned as 
an open problem in \cite{DBLP:journals/eccc/CavalarCCGHJ025}. 

\paragraph{Results.}

In this paper, we overcome these two drawbacks
by considering infinitely-often EFI (i.o.-EFI) and a slightly easier
meta-complexity problem $\GapK\Hbar$. 
We give a
characterization of infinitely-often EFI pairs in terms of the \emph{weak hardness} of a
meta-complexity problem over \emph{uniformly samplable} distributions.

Let $\GapK\Hbar(r, r + \Delta)$ be the problem of distinguishing
between the following two cases,
given a
single copy of an $n$-qubit pure state $\ket{\psi}$:
\begin{itemize}
    \item(Yes)
        $\Knet^0(\ket{\psi}) \leq r$, i.e.\ $\ket{\psi}$ is
        exactly preparable by a quantum circuit of size $r$;
    \item (No)
        $\Hbar(\ket{\psi}) \geq r + \Delta$, i.e.\ $\ket{\psi}$
        has high G\'acs complexity~\cite{gacs2001quantum}.
\end{itemize}
The problem $\GapK\Hbar$ differs from $\GapH$ 
in that the ``Yes'' instances
are required to have low $\Knet^0$-complexity 
(a measure introduced in~\cite{mora2005entanglement, mora2004algorithmic, mora2006quantum})
instead of low $\Hbar$-complexity.
Since $\Knet^0(\ket{\psi}) \lesssim \Hbar(\ket{\psi})$ for every $\ket{\psi}$,
the
``Yes'' side of $\GapK\Hbar$ is a strict subset of the ``Yes'' side of $\GapH$, 
and thus the problem $\GapK\Hbar$ is ``easier'' to solve.

Our main theorem is the following.

\begin{theorem}[Main theorem, informal]\label{thm:main-informal}
    Infinitely-often EFI pairs exist if and only if there exists an efficiently
    \emph{uniformly} samplable family of 
pure states
    $\{\ket{\psi_k}\}_{k}$, an efficiently computable
    polynomial $r(\cdot)$, and a gap function $\Delta = \omega(\log n)$
    such that $\GapK\Hbar(r, r + \Delta)$ is infinitely-often \emph{weakly} hard on
    average over $\{\ket{\psi_k}\}$, where the promise of 
    $\GapK\Hbar$ is satisfied on all
    but a negligible fraction of keys.
\end{theorem}

We highlight that the
characterization of \Cref{thm:main-informal} is ultimately
incomparable with the one obtained in~\cite{DBLP:journals/eccc/CavalarCCGHJ025}.
On the one hand, our characterization is via
\emph{weak} hardness,
a relaxation of the assumption that makes our hardness hypothesis
\emph{weaker} and the resulting evidence for EFI \emph{stronger}.
On the other hand, our characterization 
assumes the hardness of
a more restricted
meta-complexity problem 
over a more restricted family of states,
resulting in a \emph{stronger} hardness hypothesis
which is
\emph{easier} to refute. 
Finally, our result is only provable in the infinitely-often setting.

While
the above changes can be read as either a weakening or strengthening of the
result depending on which direction of the proof one focuses on (this is
discussed in more detail in \Cref{rem:tradeoffs}),
the result of 
\cite{DBLP:journals/eccc/CavalarCCGHJ025} has the advantage of
giving
both an infinitely-often and almost-always
characterization (though they phrase their results in terms of
almost-always cryptography).
Nonetheless,
as we shall see, our proof serves to highlight
the algorithmic power of assuming that i.o.-EFI pairs do not exist,
in the spirit of
previous
works 
on
algorithms implied by the non-existence
of 
cryptography
\cite{HM25, FOCS:HirNan23}.

\vspace{1em}
\noindent\emph{Shadow complexity.}
In order to prove \Cref{thm:main-informal},
we introduce a 
new measure of quantum state complexity, which we call \emph{shadow
complexity}.
The framework of \emph{classical shadows}~\cite{Huang_2020}
has become a 
pivotal tool in a wide variety of areas,
such as
cryptography~\cite{khurana2024commitments,Kretschmer21}
and
learning~\cite{DBLP:journals/corr/abs-2305-20069}.
\emph{Shadow complexity}
measures
the expected amount of computational information 
that a quantum state reveals about its typical 
classical shadow.
Given the wide applicability of classical shadows,
shadow complexity seems to be a fundamental notion
which may have further applications.

More formally, let $\ShadowGen\left(\ket{\psi}^{\otimes t}\right)$
denote the distribution over classical shadows $(C, b)$ produced by the
shadow tomography protocol of~\cite{Huang_2020}
on $t$ copies of $\ket{\psi}$. 
We define
\begin{equation*}
    \Kshd(\ket{\psi}) \;\coloneqq\;
    \E_{(C, b) \sim \ShadowGen\left(\ket{\psi}^{\otimes t}\right)}
    \bigl[\K(C, b) - \K\bigl(C, b \mid \ShadowGen\left(\ket{\psi}^{\otimes t}\right)\bigr) \bigr].
\end{equation*}
In other words,
$\Kshd(\ket{\psi})$
is
the expected number of bits by which one can compress a typical
shadow given 
a full description of the shadow tomography distribution as information.

This definition is a special case of what we
call \emph{distributional compression gain}. For any (classically or
quantumly) samplable distribution $\mathcal{D}$ of binary strings,
the compression gain
$G(\mathcal{D})$ measures the typical decrease in Kolmogorov complexity
of $x \sim \mathcal{D}$ when we know that $x$ was sampled
from $\mathcal{D}$. 
Alongside its instantiation as shadow complexity,
distributional compression may also have further applications.
For instance, 
as a first observation we note 
(\Cref{thm:owf,thm:owpuzz-shadow-estimation})
that
the weak hardness of estimating
$G(\mathcal{D})$ 
over classically 
(resp.\  quantumly) samplable
distributions
is equivalent to the existence of OWFs 
(resp.\  OWPuzz).
This follows
from the arguments
of~\cite{ilango2021hardness,DBLP:conf/eurocrypt/CavalarGGH25,DBLP:conf/crypto/HirokaM25,STOC:KhuTom25}.

\subsection{Technical Overview}

The proof of Theorem~\ref{thm:main-informal} has two directions. We
sketch each in turn.

\paragraph{From EFI Pairs to the Hardness of $\GapK\Hbar$}

One
direction of the characterization is easy to show.
A result of~\cite{DBLP:journals/eccc/CavalarCCGHJ025} shows that,
if EFI pairs exist,
then there exists a \emph{single-copy pseudorandom state generator} (1PRS)
with
$\Omega(\sqrt{n})$ stretch and $O(\log n)$
bits of advice. 
In other words, there is
a quantum polynomial-time algorithm $G$ such that,
given a key $k \in \blt^{n-\Omega(\sqrt{n})}$
and an advice $a \in \blt^{O(\log n)}$, 
on input $(k,a)$ the algorithm $G$
outputs an $n$-qubit state $\ket{\psi_{k,a}}$.
The security guarantee is that
for some $a^* \in \blt^{O(\log n)}$,
the distribution of states
$\ket{\psi_{k,a^*}}$ (where $k$ is uniformly random)
is indistinguishable from Haar-random
(given a single copy of the state)
by quantum polynomial-time adversaries.

Note that, even on incorrect advice,
the output of $G$ is always a pure state with low $\Knet^0$ complexity.
Moreover, a uniformly random computational basis state $\ket{z}$
can be easily shown to satisfy
$\Hbar(\ket{z}) \approx n$ with all but negligible probability.
Thus, if we sample with 50\% probability a random key $k$ and advice
$a$ and output $\ket{\psi_{k,a}}$, and with 50\% probability
output a uniformly random computational basis state $\ket{z}$,
the resulting distribution $\rho$ almost-always satisfies the promise.

We now claim that $\GapK\Hbar$ is weakly hard on $\rho$.
Suppose that an algorithm $A$ solves $\GapK\Hbar$ on $\rho$
correctly with probability $1-1/\poly(n)$. This means that
$A$ will almost-always output ``Yes'' on the output of $G$ with the
\emph{correct} advice.
Moreover, since a single copy of a Haar-random state is indistinguishable
from a random computational basis state, the algorithm $A$ will almost-always output
``No'' on a Haar-random state.
Thus, the algorithm $A$ would break the security of the \emph{non-uniform} 1PRS.
This means that $\GapK\Hbar$ must be weakly hard on $\rho$.

We observe that this argument also works for the $\GapH$ problem
considered in~\cite{DBLP:journals/eccc/CavalarCCGHJ025}.
In particular, EFI pairs also imply the weak hardness of $\GapH$
over a (uniformly) samplable distribution.
The other direction, as we explain next,
is where we crucially use the properties of $\GapK\Hbar$.

Importantly, this argument also holds when considering i.o.-EFI pairs,
yielding
the existence of uniform state families over which $\GapK\Hbar$ is
infinitely-often weakly hard.

\paragraph{From hardness of $\GapK\Hbar$ to EFI.}

We prove this by a win-win style argument. We start by assuming for the sake of contradiction that i.o.-EFI pairs do not exist.
If infinitely-often EFI pairs do not exist,
then neither do infinitely-often one-way puzzles~\cite{khurana2024commitments, chung2024central}\footnote{One subtle outcome of the hybrid argument used in the
reduction from OWPuzz to pseudo-entropy generators in
\cite{khurana2024commitments} is that they only get a non-uniform
OWPuzz adversary from the existence of a uniform EFI adversary. This
means that using just \cite{khurana2024commitments} here would only
give us that the non-existence of i.o.-EFI secure against uniform
adversaries implies the non-existence of i.o.-OWPuzz secure against
non-uniform adversaries with a large polynomial amount of advice.
For our argument, the
code of the adversary becomes part of the description of a simple
state, so we need a uniform adversary (which contributes an $O(1)$
amount to the description length), and therefore we use the reduction
from \cite{chung2024central}. 
    
Chung et al.'s reduction does focus (for the sake of generality) on
the non-uniform to non-uniform adversary reduction. However, the
reduction mostly just passes along non-uniformity between
adversaries. The only other use of non-uniform advice that appears
in the reduction is the $O(\log(\lambda))$ bits which give the total
next-bit-entropy of the (key, puzzle) distribution of puzzleGen.
Because this advice is so short, it can be guessed-and-checked
successfully. Moreover, Chung et al. explicitly remark that their
``results should also hold against uniform adversaries by adapting
the arguments of \cite{DBLP:conf/stoc/VadhanZ12} and
\cite{DBLP:conf/stoc/HaitnerRV10} in the uniform setting.'' This can
also be seen by a direct examination of their proof. Consequently we
can conclude that the existence of uniform adversaries breaking
i.o.-EFI implies the existence of uniform adversaries
breaking i.o.-OWPuzz.}.
We therefore assume that i.o.-one-way puzzles do not exist
and use the algorithmic power of an i.o.-one-way puzzle adversary
to construct an i.o.-EFI pair assuming the i.o.-hardness of $\GapK\Hbar$,
resulting in a contradiction.

The non-existence of i.o.-one-way puzzles
implies that 
we can (for all sufficiently large $n$)
estimate Kolmogorov complexity~\cite{DBLP:conf/eurocrypt/CavalarGGH25,DBLP:conf/crypto/HirokaM25},
and thus
compute the measure of \emph{shadow complexity} mentioned
above (given enough copies of the state).
We show the following key properties of shadow complexity 
(for some $t = \poly(n)$ where $n$ is the number of qubits of $\ket{\psi}$):
\begin{itemize}
    \item $\Kshd(\ket{\psi}) \lessapprox \Knet^0(\ket{\psi})$ (If
        $\Knet^0$ is low, then so is shadow complexity);
    \item $\Kshd(\ket{\psi}) \gtrapprox \Hbar(\ket{\psi})$ (If $\Hbar$ is
        high, then so is shadow complexity).
\end{itemize}
This means that $\Kshd$ serves as a proxy to distinguish between
low $\Knet^0$ and high $\Hbar$.
If we are promised that a state either has low $\Knet^0$
or high $\Hbar$,
then it suffices to calculate its shadow complexity
to distinguish between the two cases.

With this, we can take the following route
to construct an i.o.-EFI pair.
Let $\set{\ket{\psi_k}}_k$
be a samplable 
family of states satisfying the promise of $\GapK\Hbar$
for all but a negligible set of keys $k$,
and such that computing $\GapK\Hbar$ over random $\ket{\psi_k}$
is weakly hard.
Let $A$ be an algorithm that, given 
a random state $\ket{\psi_k}$,
with high probability 
estimates $\Kshd(\ket{\psi_k})$ correctly
given $t' = \poly(n,t)$ copies of the state.
We can sample random $\ket{\psi_k}$s
until we find a state such that
$A(\ket{\psi_k}^{\otimes t'}) = $ ``low'' (rejection sampling).
The resulting mixed state 
$\rho_0$
will 
be close to
the state
$\rho_{\low}$,
which samples from $\set{\ket{\psi_k}}_k$
conditioned on $\Kshd(\ket{\psi_k})$ being low.
Similarly, we can construct an approximation
$\rho_1$
to the mixed state
$\rho_{\high}$ which is analogously defined.
We claim that $(\rho_0,\rho_1)$ forms an i.o.-EFI pair.

Since $\rho_{\low}$ and $\rho_{\high}$
have a gap in their state complexities,
we can prove that $\rho_{\low}$ has small entropy
and $\rho_{\high}$ has high entropy.
We can then adapt arguments from~\cite{DBLP:journals/eccc/CavalarCCGHJ025}
to show that this entropy gap implies a statistical distance
between the two states, and thus between
$\rho_0$ and $\rho_1$.
Finally, we argue that an algorithm that distinguishes between
$\rho_{0}$ and $\rho_{1}$
(given a single copy of the state)
will be able to compute
$\GapK\Hbar$ over random $\ket{\psi_k}$; this follows
from the fact that shadow complexity ``interpolates'' between
low $\Knet^0$ and high $\Hbar$.
Thus, the i.o.-hardness of $\GapK\Hbar$ over random $\ket{\psi_k}$
implies that $(\rho_{0},\rho_{1})$ is an i.o.-EFI pair.

Note that it is the final stage of this argument that breaks down when
attempting to characterize almost-always EFIs. 
This is because the non-existence of OWPuzz only implies the existence of
infinitely-often probability estimation algorithms, which can then only be used
to construct an i.o.-EFI pair.\footnote{
One can view this as a contrapositive proof 
showing that i.o.-$\GapK\Hbar$ is easy
assuming that i.o.-EFI pairs do not exist. 
From this lens, the breakdown in the
almost-always cryptographic case 
comes from the fact that
    the two infinitely-often breakers need not
succeed on the same values of the parameter $n$.
Concretely, the i.o.-OWPuzz breaker is used to
build $\rho_0(1^n)$ and $\rho_1(1^n)$ at the values of $n$ where 
it works, but the i.o.-EFI breaker (guaranteed by the
non-existence of almost-always EFI) has no guarantee of succeeding at
those same values.}

Another crucial point is that the statistical distance we can obtain between
$\rho_0$ and $\rho_1$ is
very high. To ensure this, we prove the following 
lemma
(\Cref{lem:complexity-gap-trace-distance}):

\begin{quote}
    Let $\{\ket{\psi_k}\}$ be a samplable family of states, and let
    $\gamma_1$ and $\gamma_2$ be the uniform mixtures over the keys $k$
    with $\Knet^0(\ket{\psi_k}) \leq r$ and with
    $\Hbar(\ket{\psi_k}) \geq r+\Delta$, respectively.
    If an inverse-polynomial fraction of the keys satisfies
    $\Hbar(\ket{\psi_k}) \geq r+\Delta$, then
    $D(\gamma_1, \gamma_2) \geq 1 - 2^{-\Delta/2 + O(\log n)}$,
    where $D$ stands for the trace distance.
\end{quote}

\noindent
Since $\Delta = \omega(\log n)$ (see the statement of \Cref{thm:main-informal}), 
this implies that $D(\rho_0,\rho_1) = 1-\negl(n)$.
In particular,
using a known hardness amplification for EFI
pairs~\cite{bostanci2024efficient},
it suffices to have $1/\poly(n)$ computational distance between $\rho_0$
and $\rho_1$.
This translates into merely requiring weak hardness of $\GapK\Hbar$
to obtain an i.o.-EFI pair.

This step cannot be obtained from the arguments of~\cite{DBLP:journals/eccc/CavalarCCGHJ025}.
Their argument consists in applying an extractor $\Ext$
to the 
mixture $\rho$ of random $\ket{\psi_k}$.
The state $\rho$ is itself a mixture of $\rho_{\low}$ and $\rho_{\high}$,
where $\rho_{\low}$ consists of states with small $\Hbar$,
and $\rho_{\high}$ consists of states with high $\Hbar$.
They show that $\rho_{\low}$ and $\rho_{\high}$ have
small and high entropy, respectively.
Applying an extractor to $\rho$ will thus result in a mixture
approximately half of which has low entropy,
and the other half is close to the maximally mixed state.
Thus, the states $\Ext(\rho)$ and $I/2^n$ form a weak EFI pair,
where their statistical distance is only $\Omega(1)$.
The hardness amplification of~\cite{bostanci2024efficient} only works in
this case if 
no EFI distinguisher can have $\Omega(1)$ advantage.
For this reason, they can only construct the EFI pair assuming strong
hardness of $\GapH$, and they only get a weak $\GapH$ solver from the
non-existence of EFI.

\paragraph{A single-copy to multi-copy reduction.}
We end with an observation about what our proofs achieve.
Our construction of infinitely-often EFI from the hardness of $\GapK\Hbar$ is implicitly
showing a powerful algorithmic consequence from assuming that i.o.-EFIs do not
exist.
If i.o.-EFIs do not exist and if we can decide a promise property $P$ of quantum states
with probability $1-1/\poly(n)$ over a certain distribution given many
copies of the state (or an exact classical description of the state),
we show that
we can also solve it using a single copy over the same distribution.
Indeed, it suffices to use the multi-copy algorithm to generate the states
$\rho_0$ and $\rho_1$ that are a mixture of $P^{-1}(0)$ and
$P^{-1}(1)$, respectively. 
The adversary that distinguishes $\rho_0$ and $\rho_1$
will then solve the problem given a single copy
-- assuming that $\rho_0$ and $\rho_1$ have 
statistical distance close to 1. 

\subsection{Open Problems}

\paragraph{For sufficiently large $n$ characterization.}\label{open:almost-always} The least satisfying thing about this characterization is that it only characterizes the existence of infinitely-often EFIs. This may turn out to be fundamental, and a strong single copy meta-complexity solver is only constructible by making the stronger algorithmic assumption that infinitely-often EFI pairs do not exist. However, this may not be the case. There may be ways to compose the cryptography breakers such that they are both guaranteed to work together, or some other method of separating the high and low complexity states that overcomes this barrier.

\paragraph{Characterization by weak $\GapH$ hardness over uniform mixed
states.}\label{open:gapH-uniform-weak} In this paper, we give a uniform
characterization of a slightly different problem than the one considered in
\cite{DBLP:journals/eccc/CavalarCCGHJ025}. Our problem $\GapK\Hbar$
considers the promise problem of distinguishing between states with small
$\Knet^0$ complexity versus states with large $\Hbar$ complexity. In
\cite{DBLP:journals/eccc/CavalarCCGHJ025}, their problem is $\GapH$, which is
the promise problem of distinguishing between states with small
$\Hbar^\epsilon$ (a smoothed version of $\Hbar$ complexity) versus large
$\Hbar$ complexity. In this paper, we are able to show that EFI pairs exist
if and only if our problem is either weakly hard over uniformly samplable
distributions, or strongly hard over non-uniformly samplable distributions, while in
\cite{DBLP:journals/eccc/CavalarCCGHJ025} they are only able to give a
result in the non-uniform regime. Can we give a characterization of EFIs
from the weak hardness of $\GapH$ over uniformly samplable distributions? 
This would
likely require extending the techniques from one of the two papers. One
could extend our techniques by proving that states with low
$\Hbar^\epsilon$ must have low shadow complexity. Or one could extend the
techniques of \cite{DBLP:journals/eccc/CavalarCCGHJ025} by showing that the
weak security of EFI pairs with about $1/2$ distance suffices to show the
existence of standard EFI pairs.
Note, however, that the concurrent work of Batra~\cite{Batra26} (discussed below) shows
that EFI pairs are equivalent to the strong hardness of $\GapH$ over uniformly
samplable distributions. 

\paragraph{Characterization by shadow complexity.}\label{open:shadow}
While this work relies heavily on shadow complexity as a tool, we are not
able to extend the equivalence class of EFI characterizations to include
$\Kshd$. Clearly, the existence of EFIs implies the existence of keyed
distributions over which shadow complexity is single copy hard. However, we
are not able to show the converse direction. Extending our techniques to
get this result would require showing that mixed-states supported by low
shadow complexity states are far from mixed-states supported by high shadow
complexity states. Doing so would likely require novel techniques for
arguing about the entropy of the mixed states.
It is also possible that shadow complexity can be used to characterize other quantum cryptographic primitives, such as
one-way puzzles.

\paragraph{More algorithms from no EFI.}\label{open:more-efi} As mentioned
in the observation above, our proof raises the possibility of remarkably
powerful algorithms in worlds where EFI pairs do not exist. A recent work
\cite{CGG+26} showed that the non-existence of infinitely-often EFIs
implies that quantum states are efficiently verifiable, but this work
(combined with the literature on the meta-complexity and learning problems
\cite{FOCS:HirNan23}) suggests that more problems are likely to be
tractable in this setting.

\subsection{Concurrent work}

After this work was completed, we became aware of a concurrent work of Batra~\cite{Batra26} that
proves a characterization of (almost-everywhere) 
EFI pairs in terms of the \emph{strong} hardness of 
$\GapH$ (as in the previous work~\cite{DBLP:journals/eccc/CavalarCCGHJ025}) 
over \emph{uniformly} samplable distributions.
In particular, this implies that EFI pairs are equivalent to single-copy pseudorandom states (1PRS),
and solves the open problem of~\cite{DBLP:journals/eccc/CavalarCCGHJ025}, both results that we do not achieve.
Nonetheless, this is different from our work, which characterizes infinitely-often EFI pairs
by the \emph{weak} hardness of a different meta-complexity problem. Moreover, 
our proof techniques are also different; in particular, the notion of \emph{shadow
complexity} is not used in~\cite{Batra26}.

\section{Preliminaries}

In this section we introduce the basic tools from cryptography, complexity,
probability, and quantum information that we will need in the body of this
work.

\subsection{Quantum Information}

Our notation for quantum information mainly follows~\cite{NielsenChuang}. 
For a given Hilbert space $\H$, 
we use $\Lin(\H)$ and 
$\Pos(\H)$ to denote the
set of linear operators and positive semi-definite operators on $\H$. A pure quantum state is a unit vector in a Hilbert space $\H$.
A mixed quantum state is a density matrix $\rho$ in $\Pos(\H)$ with unit trace.
We use $\Density(\H)$ to denote the set of density matrices on a Hilbert space
$\H$. When considering multiple quantum systems, we use labels such as $A$ and $B$ to
refer to different systems and use $\H_A$ and $\H_B$ to denote the corresponding
Hilbert spaces.
For example, $\rho_{AB} \in \Density(\H_A \otimes \H_B)$ is a density matrix
describing a mixed state on the joint $AB$ system.
We also consider sub-normalized states $\rho$ where $\rho \in \Pos(\H)$ and
$\Tr(\rho) \le 1$.
In this case, the matrix $\rho$ is called a semi-density matrix.
We use $\SemiD(\H)$ to denote the set of semi-density matrices.

Various distance measures between two quantum states are needed.
For density matrices $\rho$ and $\sigma$, we use $D(\rho, \sigma)$ to denote
their trace distance:
\begin{equation*}
  D(\rho, \sigma) = \frac{1}{2} \norm{\rho - \sigma}_1.
\end{equation*}
The trace distance generalizes the total variation distance between probability
distributions.
For pure states $\ket{\psi}$ and $\ket{\phi}$, the trace distance can be
computed as $\sqrt{1 - \abs{\braket{\psi | \phi}}^2}$.

Another commonly used quantity measuring the closeness of two quantum states is
the fidelity:
\begin{equation*}
  F(\rho, \sigma)= \norm{\sqrt{\rho} \sqrt{\sigma}}_1.
\end{equation*}
For pure states $\ket{\psi}, \ket{\phi} \in \H$, we have
$F(\ket{\psi}, \ket{\phi}) = \abs{\braket{\psi | \phi}}$.
Fidelity can be seen as a quantum generalization of the Bhattacharyya
coefficient for two probability distributions,
$\mathrm{BC}(p,q) = \sum_i \sqrt{p_i q_i}$.
Uhlmann's theorem characterizes the fidelity of two mixed states
$\rho, \sigma \in \Density(\H_A)$ as the maximum overlap of their purifications:
$F(\rho, \sigma) = \max_{\ket{\psi}, \ket{\phi}} \abs{\braket{\psi|\phi}}$,
where $\ket{\psi}, \ket{\phi} \in \H_A \otimes \H_B$ are purifications of $\rho$
and $\sigma$, respectively, and system $B$ is a copy of system $A$ with the same
dimension.

\begin{lemma}[Fuchs-van de Graaf inequalities Theorem 3.33
  of~\cite{Wat18}]\label[lemma]{lem:ineq-fuchs-vdgraff}
  For any mixed states $\rho$ and $\sigma$, we have
  \begin{equation*}
    D (\rho, \sigma) \geq 1 - F(\rho, \sigma).
  \end{equation*}
\end{lemma}

\begin{definition}
We say that
$\set{\ket{\psi_k}}_{k \in \{0,1\}^*}$ is an 
\emph{efficiently samplable distribution of keyed states}
if there exists a QPT quantum algorithm $G$
such that $\forall k \in \{0,1\}^*: G(1^{|k|},k) = \ket{\psi_k}$. Let $p(\cdot)$ be a polynomial function.
We say that $\set{\ket{\psi_{k,i}}}_{k \in \blt^*, i \in [p(|k|)]}$ is a 
\emph{
non-uniformly
samplable family of keyed states}
if there exists a QPT algorithm that can sample the state family according to the key $k$ and the classical advice $i$. Namely, $G(1^{|k|}, k, i) = \ket{\psi_{k,i}}$.
\end{definition}

We will also need the notion of \emph{probability estimation} over a samplable
distribution.

\begin{definition}[Probability estimation]
        \label[definition]{def:prob-estimation}
Let $\mathcal D = \set{\mathcal D_n}_{n \in \bbn}$ be a family of quantum
samplable distributions. For $x \in \blt^{n}$, let $p_x$ be the probability that
$x$ is sampled from $\mathcal D_n$. We say that an algorithm $\mathcal A$
\emph{performs probability estimation on $\mathcal D$ infinitely often with
error at most $\eps$ and precision $\delta$} if, for infinitely many
$n \in \bbn$, we have
\begin{equation*}
    \Pr_{x \sim \mathcal D_n,\, \mathcal A}
    \Bigl[\Bigl|\mathcal A(x) - \log \frac{1}{p_x}\Bigr| \leq \delta\Bigr]
    \geq 1-\eps .
\end{equation*}
If the algorithm succeeds
for all sufficiently large $n \in \bbn$ instead, we
say that $\mathcal A$ performs probability estimation on $\mathcal D$
\emph{almost everywhere} with error at most $\eps$ and precision $\delta$.
The same definition applies to classically samplable families, with $\mathcal A$
a classical polynomial-time algorithm.
\end{definition}

\subsection{Kolmogorov Complexity}
\label{sec:kolmogorov}

In this paper we will use several notions of Kolmogorov complexity. The most well-known of these is the standard prefix-free classical Kolmogorov complexity of binary strings which we denote by $\K(x)$.

\begin{definition}\label[definition]{def:K-complexity}
Let $\cU$ be a universal 
    prefix-free 
    Turing machine.
    For strings $x \in \{0,1\}^*$, 
    the 
Kolmogorov complexity $\K_\cU(x)$ of $x$ is the length of
    the shortest program $p$ such that $\cU(p)$ will halt and output $x$
    after a finite number of steps.
\end{definition}
We clarify that, here and in the rest of the paper, by ``length of a
program $p$'' we mean the length of the string corresponding to $p$ when
viewed as an input to the universal Turing machine $\cU$ (we do not mean the
size of the program $p$ in terms of some set of gates).

Because for any two universal Turing machines $\cU$ and $\cU'$ there exists some
constant $c$ such that for all $x$, $|\K_\cU(x)-\K_\cU'(x)|<c$, the choice of
universal Turing machine is unimportant to us. So, as is standard \cite{DBLP:series/txcs/LiV19}, we choose to fix some
universal Turing machine $\cU$, and simply write $\K(x)$, dropping the
subscript.

In this work we are interested in the complexity of quantum states,
and we will use several generalizations of Kolmogorov complexity that allow
us to measure their complexity. The first of these was introduced by Mora
and Briegel~\cite{mora2004algorithmic,mora2006quantum} and can be thought
of as measuring the amount of classical information required to generate a
good approximation of the state of interest. It is defined relative to some
choice of a universal classical Turing machine $\cU$ and a universal quantum
gate set $B$. It measures the length of the shortest program on which the
universal classical Turing machine outputs a description of a quantum
circuit $C$ that, when 
given $\ket{0 \cdots 0}$ as input, outputs a state
which is $\eps$-close to the state of interest. 

\begin{definition}[\emph{$\Knet^\epsilon$-complexity}~\cite{mora2004algorithmic, mora2006quantum}]\label[definition]{def:Knet-complexity}
Let $U$ be a universal Turing machine, $B$ a universal set of quantum
gates, and $\mathcal{C}^B$ be the set of circuits composed of gates from $B$. Let $\eps \in [0,1]$. For a pure state $\ket{\psi}$, we define
its \emph{$\Knet^\epsilon$-complexity} as:
\begin{equation*}
  \Knet^{U,B,\eps} (\ket{\psi}) = \min_{p}
  \bigl\{\abs{p} : C = U(p) \in 
\mathcal{C}^B
      \text{ and }
  \abs{\bra{\psi}C \ket{0^{m}}}^2 \geq 1 - \eps \bigr\},
\end{equation*}
where the minimum is taken over program descriptions $p$, and 
$\mathcal{C}^B$
is the set of quantum circuits of finite size consisting of gates from $B$ (here, $m$ denotes the size of inputs to $C$, which can depend on $C$).
\end{definition}

Since $B$ and $\cU$ are universal, this definition changes only by a just barely super-constant factor when we
change our choice of $\cU$ or $B$ \cite[Appendix A]{DBLP:journals/eccc/CavalarCCGHJ025}. So, going forward, we will
simply fix a choice of $\cU$ and $B$ and write
$\Knet^{\eps}(\ket{\psi})$, dropping the superscripts.

The second notion that we will use was introduced by G\'{a}cs~\cite{gacs2001quantum} and
generalizes the definition of the classical Kolmogorov complexity $\K(x)$
when viewed as the negative logarithm of the probability of $x$ being
output by the ``universal distribution''.
Following the convention of \cite{DBLP:journals/eccc/CavalarCCGHJ025}, we  generalize $D_U$ to the universal \emph{semi-density
matrix}\footnote{
    Similar to a semi-distribution,
    a semi-density matrix is defined as
    some $\sum_i c_i\ket{\phi_i}\bra{\phi_i}$ where the $c_i$'s add up to less
    than or equal to 1.
} 
defining $\udm_n$ to be the
semi-density matrix
that assigns to a state $\ket{\psi}$ over $n$ qubits weight equal to the sum,
over all $\sigma$, of the probability that $D_U$ outputs a classical description of a quantum circuit
$C$ such that $C\ket{0}^{\infty} = \ket{\psi} \otimes \ket{\sigma}$. Towards this,
we fix some finite universal set of quantum gates, and consider circuits
consisting of gates from this set. While this definition does not exactly
match the one originally given by G\'{a}cs', it has been shown~\cite[App
6]{DBLP:journals/eccc/CavalarCCGHJ025} that the definitions are
equivalent and invariant with respect to gate set and universal machines.

\begin{definition}[``$\Hbar$-complexity''~\cite{gacs2001quantum}]
\label[definition]{def:hbar}
Let $U$ be a universal Turing machine, and $B$ a universal set of quantum
gates. For a pure state $\ket{\psi}$ over $n$ qubits, we define its $\Hbar$-complexity as
\begin{equation*}
\Hbar^{U,B}(\ket{\psi}) = - \log \braket{\psi | \udm_n | \psi},
\end{equation*}
where $\udm_n$ is the universal semi-density matrix defined with respect to $U$ and $B$.
\end{definition}

We can combine these two previously studied notions of quantum Kolmogorov
complexity together to get the following promise problem. Looking ahead,
one of our main results, Theorem~\ref{thm:main}, shows that average-case hardness
of this problem on some efficiently samplable distribution of keyed states
(for the appropriate ``gap'' parameter $\Delta$) is equivalent to the
existence of EFI pairs.
\begin{definition}[The $\GapK\Hbar(r, r+\Delta)$ problem]
    \label[definition]{def:gapkh}
Let $r, \Delta$ be functions of $n$. 
We define
$\GapK\Hbar(r, r+\Delta)$ as the following (promise) problem: given a \emph{single} copy of a state $\ket{\psi}$ on some number $n$ of qubits,
decide whether 
\begin{itemize}
    \item
$\Knet^{0}(\ket{\psi})\leq r(n)$, outputting 1;
        or
\item
        $\Hbar(\ket{\psi})\geq r(n)+\Delta(n)$, outputting 0.
\end{itemize}
\end{definition}
\begin{definition}[Weak  hardness of $\GapK\Hbar$]\label[definition]{def:strong-hardness}
   We say that $\GapK\Hbar(r, r+\Delta)$ is infinitely-often weakly hard over a keyed
   family of states $\{\ket{\psi_k}: k \in
   \{0,1\}^{n(\lambda)}\}_{\lambda \in \mathbb{N}}$ (for polynomial $n$)
   if there exists a polynomial $p$ such that, for any QPT adversary
   $\mathcal{A}$, for infinitely many $\lambda \in \mathbb{N}$, the
   adversary incorrectly classifies $\ket{\psi_k}$ with probability at
   least $1/p$, i.e.:
    \begin{equation*}
        \Pr_{\mathcal{A}, k \leftarrow \{0,1\}^{n(\lambda)}}[(\mathcal{A}(\ket{\psi_k})\to0\, \wedge \, \Knet^{0}(\ket{\psi_k}) \leq r)\, \vee\,(\mathcal{A}(\ket{\psi_k})\to1\, \wedge \, \Hbar(\ket{\psi_k}) \geq r+\Delta) ] \geq 1/p(\lambda).
    \end{equation*}
\end{definition}
\subsection{Classical Shadow Tomography}

We recall the Classical Shadow Tomography algorithm of~\cite{Huang_2020}.
\begin{algorithm}[H]
    \caption{Shadow Tomography algorithm ($\ShadowGen$)~\cite{Huang_2020}.}
    \label{alg:shadowgen}
\begin{algorithmic}[1]
\State \textbf{Input:} $\ket{\psi}^{\otimes t}$, $t$
    \State Sample $t$ 
Clifford unitaries 
$C^{(1)},\dots,C^{(t)}$
    independently at random
    \State For $i \in [t]$, let
$b^{(i)}$ 
    be the result of the measurement of 
$C^{(i)}\ket{\psi}$ 
    in the computational basis
    \State Output 
$(C^{(1)},\dots,C^{(t)},b^{(1)},\dots,b^{(t)})$
\end{algorithmic}
\end{algorithm}

\begin{theorem}[\protect{\cite{Huang_2020}, see also~\cite[Theorem 4.1]{khurana2024commitments}}]
    \label{thm:shadow}
There exists a function $t$ of $\epsilon, \delta >0$, such that $t=O(\log(1/\delta)/\eps^2)$, and a deterministic (though inefficient) estimator function $E$ such that the following holds.
    Let $\set{M_i}_{i \in [N]}$ be any set of observables such that
    $\Tr(M_i^2) \leq 1$ for all $i \in [N]$. 
    Then,
    \begin{equation*}
        \Pr_{S \flws \ShadowGen\left(\ket{\psi}^{\otimes t}\right)}
        \left[ \forall i \in [N],
            \abs{E(S,M_i) - \bra{\psi}M_{i}\ket{\psi}}
            \leq
            \eps
        \right]
        \geq
        1-N\delta.
    \end{equation*}
\end{theorem}

\subsection{Quantum Cryptography}

We recall several infinitely-often varieties of quantum cryptographic primitives used in this paper.

\begin{definition}[Infinitely Often $\EFI$]\label[definition]{def:io-EFI}
  We call two families of mixed states $\{\rho_{0, \lambda}\}_\lambda$ and
  $\{\rho_{1, \lambda}\}_\lambda$ an infinitely-often $\EFI$ pair if there exists a QPT algorithm $G$ such that for any  QPT adversary $\cA$ there are an infinite number of $\lambda \in \mathbb{N}$ such that all of the following conditions hold simultaneously:
  \begin{description}
    \item[Efficient Generation:] $G$ takes
          input $(1^\lambda, b)$ for integer $\lambda$ and $b \in \bit$, and
          outputs the mixed state $\rho_{b, \lambda}$.
    \item[Statistically Far:]
          $D(\rho_{0, \lambda}, \rho_{1, \lambda}) \ge 1-\negl(\lambda)$.
    \item[Computational Indistinguishability:] For QPT adversary $\cA$, we
          have
          \begin{equation*}
            \abs{\Pr[\cA(1^\lambda, \rho_{0, \lambda})=1] -
              \Pr[\cA(1^{\lambda}, \rho_{1, \lambda})=1]} \leq \negl(\lambda).
          \end{equation*}
  \end{description}
\end{definition}

We also need to introduce the notion of OWPuzz, which is necessary in our meta-complexity characterization of EFI.

\begin{definition}[Infinitely Often $\OWP$]
An $(\alpha,\beta)$ infinitely-often one-way puzzle (OWPuzz) is a pair of a sampling
algorithm and a verification function $(\mathsf{Samp},\mathsf{Ver})$
with the following syntax:
\begin{enumerate}
    \item $\mathsf{Samp}(1^\lambda) \to (k,s)$ is a uniform QPT
    algorithm which outputs a pair of classical strings $(k,s)$. We
    refer to $s$ as the puzzle and $k$ as the key. Without loss of
    generality, we can assume $k \in \{0,1\}^\lambda$.

    \item $\mathsf{Ver}(k,s) \to b$ is some possibly uncomputable
    function which takes in a key and puzzle and outputs a bit
    $b \in \{0,1\}$.
\end{enumerate}
For all
    non-uniform 
    
    QPT algorithms $\mathcal{A}$ and infinitely many $\lambda$ they simultaneously satisfy the following properties:
\begin{enumerate}
    \item \textbf{Correctness.}
    The outputs of the sampler pass verification with overwhelming
    probability:
    \[
        \Pr_{(k,s)\leftarrow \mathsf{Samp}(1^\lambda)}
        \left[
            \mathsf{Ver}(k,s) = 1
        \right]
        \geq 1-\alpha .
    \]

    \item \textbf{Security.} Given a puzzle $s$, it is computationally
    infeasible to find a key which verifies. That is,
    \[
        \Pr_{(k,s)\leftarrow \mathsf{Samp}(1^\lambda)}
        \left[
            \mathsf{Ver}(\mathcal{A}(s),s) = 1
        \right]
        \leq \beta .
    \]
\end{enumerate}
If for all $c$, $(\mathsf{Samp},\mathsf{Ver})$ is a
$(\lambda^{-c},\lambda^{-c})$ one-way puzzle, then we say that
$(\mathsf{Samp},\mathsf{Ver})$ is a strong OWPuzz and omit the
constants. When unambiguous, we simply say that such a strong OWPuzz
$(\mathsf{Samp},\mathsf{Ver})$ is an OWPuzz.
\end{definition}

\begin{definition}[Infinitely Often Single-copy Pseudorandom State ($\OnePRS$)]
  A state family $\{\ket{\phi_{k}}\}$ of $n(\lambda)$ qubits and key length
  $\ell(\lambda)$ is called infinitely-often single-copy pseudorandom if the following conditions
  hold:
  \begin{description}
    \item[Efficient Preparation:] There is a QPT algorithm $G$ that on input
          $(1^{\lambda}, k)$ prepares the state $\ket{\phi_{k}}$.
    \item[Single-copy Pseudorandom Property:] For any QPT adversary $\cA$, there
          exists a negligible function $\negl(\cdot)$ such that for infinitely many $\lambda \in \bbn$ and
          $n=n(\lambda)$,
          \begin{equation}
            \abs{\Pr_{k} \bigl[ \cA(1^{\lambda}, \ket{\phi_k}) = 1 \bigr] -
              \Pr_{\ket{\phi}\gets \mu_{n} } \bigl[ \cA(1^{\lambda},
              \ket{\phi}) = 1 \bigr] } = \negl(\lambda),
          \end{equation}
          where $\mu_{n}$ is the Haar measure on $n(\lambda)$-qubit states.
    \item [Stretch Property:] The length $\ell(\lambda)$ of the key $k$ is
          strictly less than the number of qubits $n(\lambda)$.
  \end{description}
\end{definition}
 \section{Distributional Compression Gain}

In this section, we introduce distributional compression gain. This gives a general framework of which shadow complexity, the main object of study of this work, is a special case.

First, we review mutual information and its algorithmic analogue.
Recall that for any pair of (correlated) random variables $(X,Y)$, their mutual
information $I(X;Y)$ is defined as
\begin{align*}
  I(X;Y) \coloneq H(X)-H(X\mid Y) = \E_{(x,y) \sim (X,Y)}
  \Bigl(\log \frac{1}{p_x} - \log \frac{p_y}{p_{x,y}}\Bigr).
\end{align*}

Following~\cite{GTV01}, for any two strings $x,y$, the information in $y$ about $x$ is defined as
\begin{align*}
    I(x:y) \coloneq K(x)-K(x\mid y) \stackrel{+}{=} K(x)+K(y)- K(x,y).
\end{align*}

We can similarly define the mutual information between bit strings and distributions or states. For any bit string $x$ and distribution $\mathcal D$, define
\begin{align*}
    I(x:\mathcal D) \coloneqq K(x) - K(x\mid \mathcal D),
\end{align*}
where $\K(x \mid \mathcal{D})$ and $\K(x \mid \ket{\psi})$ mean the size of the minimal program that prints $x$ with access to a canonical full (classical) description of $\mathcal{D}$ and $\ket{\psi}$. \footnote{There are many different notions of the full description of a classical distribution $\mathcal{D}$, we give two examples here. First, a description of the sampling algorithm, namely a Turing machine $M$ that can sample bit strings according to $\mathcal{D}$. Second, the description of the probability mass function, namely a Turing machine $M$ which takes in $x,\epsilon$ and returns a binary representation of $\Pr[x \la D]$ accurate up to $\epsilon$ additive error. In this paper, we take $\K(x |\cD)$ to equal the maximum over all implementations $M$ which satisfy the second definition. This is a more canonical notion of the full description of a distribution, and taking the maximum over all implementations requires the description to only take advantage of the information provided by $M$ and not any of its internal code. Similarly we take $\K(x \mid \ket{\psi})$ to be the shortest program which can take in any Turing machine $M$ which given $y$ computes the amplitude of $\ket{\psi}$ of computational basis state $y$, and ultimately output $x$. Note that in both cases we assume that $D$ is a computable distribution and we would need to consider some form of oracle access in our definition if we wished to allow conditioning on uncomputable distributions.}

\begin{definition}\label[definition]{def:compress-gain}
    For any distribution $\mathcal D$, define the \emph{distributional compression gain} 
    of $\mathcal D$ as
\begin{align*}
    G(\mathcal D) \coloneqq \E_{x\sim \mathcal D} I(x:\mathcal D) = \E_{x \sim \mathcal D} \bigl[K(x) - K(x\mid \mathcal D)\bigr]\,.
\end{align*}
\end{definition}

Roughly speaking, $G(\mathcal D)$ measures the expected decrease in the Kolmogorov complexity of a random sample $x$ once we know that $x$ is sampled according to $\mathcal D$.
The distributional compression gain does not estimate the hardness of generating the distribution, but rather the amount of information that the distribution provides about a typical sample. It is possible that every $x$ sampled from $\mathcal D$ has small $\K(x)$, while the distribution itself is hard to describe. Roughly speaking, $G(\mathcal D)$ estimates the ``similarity'' between $\mathcal D$ and the universal distribution. 
In more detail, $\K(x)$ is approximately the negative-log of the probability that $x$ is output by the universal distribution, and $\K(x\mid \mathcal D)$ is approximately the negative-log of the probability that $x$ is output by $\mathcal D$. So $G(\mathcal D)$ characterizes how much $\mathcal D$ deviates from the universal distribution. This intuition is formalized later in~\cref{thm:compression-gain-kl-divergence}.

We first state a coding theorem for samplable distributions.

\begin{theorem}[Incompressibility and average case coding]\label{thm:coding-theorem}
    For any family $\mathcal D= \{\mathcal D_n\}_{n \in \mathbb N}$ of (not necessarily efficiently, but still computable) samplable distributions, there exists a fixed constant $C$ independent of $\mathcal D$ such that, for any $\Delta \geq C \log n$ and sufficiently large $n$, we have
    \begin{align*}
        \Pr_{x \sim \mathcal D_n}\Bigl[\Bigl|K(x)- \log \frac{1}{p_{\mathcal D_n}(x)}\Bigr| \geq \Delta\Bigr] \leq 2^{-\Delta}.
    \end{align*}
\end{theorem}
\begin{proof}
    There exists a classical algorithm that, given $x$, computes the probability $\Pr[x \la D]$ that $\mathcal D_n$ outputs $x$. Fix an efficient sampler for $\mathcal D_n$ using $r(n)=\poly(n)$ random bits, enumerate all random tapes $u \in \{0,1\}^{r(n)}$, and count the fraction of tapes for which the sampler outputs $x$. Let $\rho$ be such a program; its size can be bounded by $|\mathcal D_n|+O(1) = C_1\log n + |\mathcal D|$, where $|\mathcal D|$ refers to the size of the Turing machine that takes $1^n$ as input and output $\mathcal D_n$. $\{\mathcal D_n\}$ is a samplable distribution family so $|\mathcal D|$ is constant.
If we sort the strings in $\{0,1\}^n$ in decreasing order of probability, then the string $x$ appears among the first $\bigl\lceil \frac{1}{p_{\mathcal D_n}(x)} \bigr\rceil$ elements of the list. Thus, we can specify the index of $x$ in the list with $\log \frac{1}{p_{\mathcal D_n}(x)} +O(1)$ bits and a universal Turing machine can recover $x$ given a program of size $\log \frac{1}{p_{\mathcal D_n}(x)} + |\mathcal D| + C_1\log n$. Thus, we have $\K(x) \leq \log \frac{1}{p_{\mathcal D_n}(x)} + C_1 \log n + |\mathcal D| \leq \log \frac{1}{p_{\mathcal D_n}(x)}+\Delta$ for sufficiently large $n$.
    That is, $\K(x) \leq \log \frac{1}{p_{\mathcal D_n}(x)}+\Delta$ always holds, and $\bigl|K(x) -  \log \frac{1}{p_{\mathcal D_n}(x)}\bigr| \geq \Delta$ if and only if $ K(x) \leq  \log \frac{1}{p_{\mathcal D_n}(x)} - \Delta$. Therefore, for sufficiently large $n$,
    \begin{align*}
        \Pr_{x \sim \mathcal D_n}\Bigl[\Bigl|K(x)- \log \frac{1}{p_{\mathcal D_n}(x)}\Bigr| \geq \Delta\Bigr] &=  \Pr_{x \sim \mathcal D_n}\Bigl[K(x) \leq  \log \frac{1}{p_{\mathcal D_n}(x)} - \Delta\Bigr].
    \end{align*}
    Let $A$ be the set of $x$ such that $\K(x) \leq  \log \frac{1}{p_{\mathcal D_n}(x)} - \Delta$, then we have
    \begin{align*}
        \Pr_{x \sim \mathcal D_n}\Bigl[K(x) \leq  \log \frac{1}{p_{\mathcal D_n}(x)} - \Delta\Bigr] &= \Pr_{x \sim \mathcal D_n} \bigl[x \in A\bigr] \\
        &= \sum_{x \in A} p_{\mathcal D_n}(x) \\
        &\leq 2^{-\Delta} \sum_{x \in A} 2^{-K(x)} \\
        &<2^{-\Delta}.
    \end{align*}
    The last inequality follows from Kraft's inequality.
\end{proof}
\begin{remark}
    Here we consider the prefix-free Kolmogorov complexity $\K(x)$ for a cleaner $2^{-\Delta}$ bound. If we use the plain Kolmogorov complexity $C(x)$, then the bound contains a $\poly(n)$ factor, which does not affect our proof, but does make the analysis more unpleasant.
\end{remark}
\begin{remark}[Conditional incompressibility and coding]
    The argument also works for parametrized families of distributions: for any parametrized family $\mathcal D = \{\mathcal D_k\}_{k \in \{0,1\}^*}$, writing $p_k$ for the probability mass function of $\mathcal D_k$, there exists a fixed constant $C$ such that, for any sufficiently large $n = |k|$ and $\Delta \geq C \log n$, we have
    \begin{align*}
        \Pr_{x \sim \mathcal D_k}\Bigl[\Bigl|K(x \mid \mathcal D_k)- \log \frac{1}{p_k(x)}\Bigr| \geq \Delta\Bigr] \leq 2^{-\Delta}.
    \end{align*}
    The proof is essentially the same: given a description of $\mathcal D_k$, we can encode any $x$ with $\log \frac{1}{p_k(x)} + O(\log n)$ bits, and the counting argument also works.
\end{remark}

For distributional compression gain, we also have the following coding theorem.
\begin{theorem}\label{thm:compression-gain-kl-divergence}
    Let $\{\mathcal D_k\}_{k \in \{0,1\}^{*}}$ be a family of efficiently preparable distributions. Namely, there exists an efficient  program $P$ that takes $1^n$ and $k \in \{0,1\}^n$ as input and samples from the distribution $\mathcal D_k$ over $m(n)$-bit strings. For any $n \in \mathbb N$, let $\mathcal D_{\mathrm{mix},n}$ be the distribution that uniformly samples a random $k \in \{0,1\}^n$ and then samples according to $\mathcal D_k$. Let $p_k$ and $p_{\mathrm{mix},n}$ denote the probability mass functions of $\mathcal D_k$ and $\mathcal D_{\mathrm{mix},n}$, respectively.
    Then for any $\delta = \omega(\log n)$,
    \begin{align*}
    \Pr_{k \sim \{0,1\}^n} \bigl[ \bigl|G(\mathcal D_k) - D_{\mathrm{KL}}(\mathcal D_k \| \mathcal D_{\mathrm{mix},n})\bigr| \geq \delta \bigr] \leq \frac{4(n+m(n))}{\delta} 2^{-\delta/3}\,,
    \end{align*}
    where $D_{\mathrm{KL}}$ stands for the Kullback-Leibler divergence.
\end{theorem}
\begin{proof}
    We will abbreviate $m(n)$ as $m$ in the following proof.

    Expanding the definition of the KL divergence,
    \begin{align*}
        D_{\mathrm{KL}}(\mathcal D_k \| \mathcal D_{\mathrm{mix},n}) = \E_{x \sim \mathcal D_k} \Bigl(\log \frac{1}{p_{\mathrm{mix},n}(x)} - \log \frac{1}{p_k(x)}\Bigr).
    \end{align*}
    Thus it is enough to show that, for any $\delta = \omega(\log n)$:
    \begin{itemize}
        \item For $x \sim \mathcal D_{\mathrm{mix},n}$, except with probability at most $2^{-\delta/3}$, $\bigl|\log \frac{1}{p_{\mathrm{mix},n}(x)} -K(x)\bigr| \leq \delta/3$.
\item For any $k \in \{0,1\}^n$, except with probability at most $2^{-\delta/3}$ over $x \sim \mathcal D_k$, $\bigl|\log \frac{1}{p_k(x)}-K(x \mid \mathcal D_k)\bigr| \leq \delta/3$.
    \end{itemize}
    Both arguments follow from coding theorems.

    According to~\Cref{thm:coding-theorem}, both bounds hold. So we can conclude that for $x \sim \mathcal D_{\mathrm{mix},n}$, except with probability at most $2^{-\delta/3+1}$,
    \begin{align*}
        \Bigl| \log \frac{p_k(x)}{p_{\mathrm{mix},n}(x)} - \bigl(K(x)-K(x\mid \mathcal D_k)\bigr) \Bigr| \leq 2\delta/3.
    \end{align*}
    For any $k$, define $q_k = \Pr_{x \sim \mathcal D_k}\Bigl[ \Bigl|\log \frac{p_k(x)}{p_{\mathrm{mix},n}(x)} -\bigl(K(x)-K(x \mid \mathcal D_k)\bigr)\Bigr| \geq 2\delta /3\Bigr]$, then $\E_k q_k \leq 2^{-\delta/3+1}$. 

    Then according to Markov's inequality, we have 
    \begin{align*}
        \Pr_{k}\Bigl[q_k \geq \frac{\delta}{3(n+m)}\Bigr] \leq \frac{3(n+m)}{\delta} \E_k q_k \leq \frac{3(n+m)}{\delta} 2^{-\delta/3+1}.
    \end{align*}

    For any $q_k \leq \frac{\delta}{4(n+m)}$, we have that
    \begin{align*}
        \bigl|G(\mathcal D_k) - D_{\mathrm{KL}}(\mathcal D_k \| \mathcal D_{\mathrm{mix},n})\bigr| &\leq \E_{x \sim \mathcal D_k} \Bigl| \log \frac{p_k(x)}{p_{\mathrm{mix},n}(x)} - \bigl(K(x)-K(x\mid \mathcal D_k)\bigr) \Bigr| \\
        &\leq 2\delta (1-q_k)/3 + (n+m + O(1))q_k \leq \delta.
    \end{align*}
    The last inequality follows from the fact that $\bigl|K(x)-K(x \mid \mathcal D_k)\bigr| \leq m + O(1)$ (the string $x$ has length $m$, so has Kolmogorov complexity at most $m+O(1)$), and $\log \frac{p_k(x)}{p_{\mathrm{mix},n}(x)}\leq n$ ($\mathcal D_{\mathrm{mix},n}$ samples from $\mathcal D_k$ with probability $2^{-n}$, so $p_{\mathrm{mix},n}(x) \geq 2^{-n}p_k(x)$).
    
    We conclude that
    \begin{align*}
        \Pr_{k \sim \{0,1\}^n}\bigl[ \bigl| G(\mathcal D_k) -D_{\mathrm{KL}}(\mathcal D_k \| \mathcal D_{\mathrm{mix},n}) \bigr| \geq \delta \bigr] &\leq \Pr_{k \sim \{0,1\}^n} \Bigl[q_k \geq \frac{\delta}{3(n+m)}\Bigr] \leq \frac{4(n+m)}{\delta}2^{-\delta/3+1}.
    \end{align*}
\end{proof}

We include the following result to both provide intuition for $G$ and our OWPuzz result, and as a result of independent interest.

\begin{theorem}
    \label{thm:owf}
    If OWFs do not exist, then, for every 
keyed
    classically samplable
    distribution family $\{\mathcal D_k\}_{k \in \{0,1\}^*}$ and every
    polynomial $q$, we can estimate $G(\mathcal D_k)$ 
infinitely often
    with error at most $1/q(n)$ and precision $O(\log n)$.
\end{theorem}
\begin{proof} 
    If OWFs do not exist then there are infinitely-often probability
    estimation algorithms~\cite{FOCS:ImpLev90,ilango2021hardness}.
    Let $\mathcal D_{\mathrm{mix},n}$ be the distribution obtained by first sampling $k$ uniformly and then sampling from $\mathcal D_k$. 
    We estimate
    \begin{equation*}
        D_{\mathrm{KL}}(\mathcal D_k \| \mathcal D_{\mathrm{mix},n})
    \end{equation*}
    as follows. Consider the distribution $\cD'$ which picks $b \sim \zo$, samples $k \sim \zo^n$ and $x \sim \cD_k$; outputting $(k,x)$ if $b = 0$, and outputting just $x$ if $b = 1$. 
    
    $$\Pr[x \la \cD_k] = 2\Pr[x,k \la \cD']$$

    and 
    
    $$\Pr[x \la \cD_{\mathrm{mix},n}] = 2\Pr[x \la \cD'].$$

    Given a probability estimator for $\cD'$ that works for infinitely many $n$, that estimator can be used as a 
    probability estimator for both $\mathcal D_k$ and $\mathcal D_{\mathrm{mix},n}$. To estimate $D_{\mathrm{KL}}(\mathcal D_k \| \mathcal D_{\mathrm{mix},n})$ we sample $x_1,\ldots,x_T \sim \mathcal D_k^{\otimes T}$ and average the estimates of
    \begin{equation*}
        \log \frac{\Pr[x_i \la \cD_k]}{\Pr[x_i \la \cD_{\mathrm{mix},n}]}.
    \end{equation*}
    By the definition of KL divergence, this empirical average estimates $D_{\mathrm{KL}}(\mathcal D_k \| \mathcal D_{\mathrm{mix},n})$, and an additive $O(\log n)$ error in the log-probability estimates only changes the final estimate by $O(\log n)$.
    The implication from this KL-divergence formulation to the distributional compression gain formulation follows from~\Cref{thm:compression-gain-kl-divergence}: for all but a negligible fraction of keys, $G(\mathcal D_k)$ and $D_{\mathrm{KL}}(\mathcal D_k \| \mathcal D_{\mathrm{mix},n})$ differ by only $O(\log n)$ after adjusting the constants in the gap.
    Thus an efficient estimator for $G(\mathcal D_k)$ would give an efficient estimator for the KL-divergence problem, and conversely an efficient estimator for the KL-divergence problem would estimate $G(\mathcal D_k)$ within the same asymptotic precision.
\end{proof}

\begin{theorem}\label{thm:owpuzz-shadow-estimation}
    If i.o.-OWPuzzs do not exist,
    then, for every keyed quantumly samplable distribution
    family $\{\mathcal D_k\}_{k \in \{0,1\}^*}$ and every polynomial $q$,
    we can estimate $G(\mathcal D_k)$ almost everywhere with error at
    most $1/q(n)$ and precision $O(\log n)$.
\end{theorem}
\begin{proof}
    The proof is the quantum 
and infinitely-often
    analogue of the previous theorem. By the OWPuzz characterization of~\cite{DBLP:conf/eurocrypt/CavalarGGH25, DBLP:conf/crypto/HirokaM25, STOC:KhuTom25}, i.o.-OWPuzz exists if and only if there exists a parametrized quantum samplable distribution family $\{\mathcal D_k\}_{k \in \{0,1\}^*}$ for which probability estimation is weakly hard. Even more straightforwardly than above, the non-existence of i.o.-OWPuzz gives probability estimators for both $\mathcal D_k$ and for the mixture distribution $\mathcal D_{\mathrm{mix},n}$. We then estimate
    \begin{equation*}
        D_{\mathrm{KL}}(\mathcal D_k \| \mathcal D_{\mathrm{mix},n})
    \end{equation*}
    by sampling $x_1,\ldots,x_T \sim \mathcal D_k^{\otimes T}$ and averaging estimates of $\log\bigl(p_k(x_i)/p_{\mathrm{mix},n}(x_i)\bigr)$.
    Applying~\Cref{thm:compression-gain-kl-divergence} to this family translates the KL-divergence estimator to an estimator for $G(\mathcal D_k)$, and vice versa, losing only an $O(\log n)$ additive term.
    Therefore weak hardness of estimating one quantity is equivalent to weak hardness of estimating the other, which gives the claimed implication from the non-existence of i.o.-OWPuzz.
\end{proof}
 \section{Shadow Complexity of Quantum States}

In this section, we introduce a new notion of quantum state complexity, which we call \emph{shadow complexity}. This notion is key to our results. We give a formal definition and prove properties relating it to $\Knet^\eps$-complexity, introduced in Definition~\ref{def:Knet-complexity}. Informally, shadow complexity measures the amount of information about $\ket{\psi}$ that is contained in a typical shadow.

For any $m$-qubit state $\ket{\psi}$, let $\ShadowGen$ be the classical shadow tomography algorithm from~\Cref{alg:shadowgen}. Then $\ShadowGen\bigl(\ket{\psi}^{\otimes t}\bigr)$ is a distribution over pairs $(C, b)$, where $C = \bigl(C^{(1)}, \dots, C^{(t)}\bigr)$ is a $t$-tuple of Clifford unitaries and $b = \bigl(b^{(1)}, \dots, b^{(t)}\bigr)$ is a $t$-tuple of bit strings. The probability of sampling $(C, b)$ is equal to
\begin{equation*}
    p^{\ket{\psi}}(C, b) = \frac{1}{2^{t|C|}} \prod_{i=1}^t\abs{\braket{b^{(i)}|{C^{(i)}|\psi}}}^2.
\end{equation*}

\begin{definition}[Shadow complexity]
  The $t$-copy shadow complexity of a state $\ket{\psi}$ is
  \begin{equation*}
    \Kshd(\ket{\psi}) \coloneqq
    G\Bigl(\ShadowGen\bigl(\ket{\psi}^{\otimes t}\bigr)\Bigr),
  \end{equation*}
  where $G$ is the distributional compression gain defined as in~\Cref{def:compress-gain}.
  More explicitly,
  \begin{equation*}
    \Kshd(\ket{\psi})
    = \Exp_{(C,b) \flws \ShadowGen (\ket{\psi}^{\otimes t})}
    \Bigl[K(C,b) - K\bigl(C, b \mid \ShadowGen\bigl(\ket{\psi}^{\otimes t}\bigr)\bigr)
    \Bigr],
   \end{equation*}
\end{definition}

\subsection{Shadow, \texorpdfstring{$\Knet$}{}, and \texorpdfstring{$\Hbar$}{} complexity}
We now prove lower and upper bounds on shadow complexity in terms of $\Knet$-complexity. 
Before giving the formal statements and proofs, we give some high-level intuition for why the two notions are tightly related. We emphasize that the lower bound involves $\Knet^{1-\eps}$ complexity, whereas the upper bound involves $\Knet^{\eps}$ complexity. Let $\{\ket{\psi_k}\}_{k\in\{0,1\}^n}$ be a 
samplable family of states. 

    \paragraph{Shadow complexity is approximately lower bounded by $\Knet^{1-\eps}$}. The starting point is to consider a ``$(1-\eps)$-net'' for the states in the family, i.e.\ a set of states $\ket{\psi_{k_1}}, \ldots, \ket{\psi_{k_M}}$ with the following property: for every $k \in \{0,1\}^n$, there exists an $i$ such that $\abs{\braket{\psi_{k_i}| \psi_k}}^2 \geq \eps$. Then consider the subset $T$ of indices $i \in [M]$ such that $\Kshd(\ket{\psi_{k_i}}) \leq \Knet^{1-\eps}(\ket{\psi_k})$\footnote{The technical issue here is that Kolmogorov complexity is not computable, but according to~\Cref{thm:compression-gain-kl-divergence}, $D_{KL}(\ShadowGen(\ket{\psi_k}^{\otimes t}) \mid \mathcal D_{\mathsf{mix},n })$ is a nice approximation of $\Kshd(\ket{\psi_k})$, where $\mathcal D_{\mathsf{mix},n}$ is the uniform mixture of all $\Kshd(\ket{\psi_k})$, so actually we will lower bound $D_{KL}(\ShadowGen(\ket{\psi_k}^{\otimes t})$ with $\Knet^{1-\eps}$ and relate it with $\Kshd(\psi_l)$ using~\Cref{thm:compression-gain-kl-divergence}.}. The crux of the proof is to argue that $T$ is small. For this to hold, $t$ must be large enough for shadow tomography to be sufficiently faithful. We defer the details. Once we have established that $T$ is small, one can consider two cases:
\begin{enumerate}
\item $\abs{\braket{\psi_{k_i}| \psi_k}}^2 \geq \eps$ for some $i \in T$. In this case, one can argue that $\Knet^{1-\eps}(\ket{\psi_k})$ is small, and hence is lower bounded by the shadow complexity. Indeed, a good description of $\ket{\psi_k}$ consists of a description of the set $T$ (which can be described using the number $\Knet^{1-\eps}(\ket{\psi_k})$ and the description of the sampling procedure), together with the index $i$ in $T$. Here $\Knet^{1-\eps}(\ket{\psi_k})$ captures the minimum description size of a program that outputs a state with $\eps$ overlap with $\ket{\psi_k}$.
\item $\abs{\braket{\psi_{k_i}| \psi_k}}^2 < \eps$ for all $i \in T$. Then $\abs{\braket{\psi_{k_i}| \psi_k}}^2 \geq \eps$ for some $i\notin T$. By definition of $T$, this index $i$ satisfies $\Kshd(\ket{\psi_{k_i}}) > \Knet^{1-\eps}(\ket{\psi_k})$. It remains to ask whether the same lower bound also holds for $\Kshd(\ket{\psi_{k}})$. This can be ensured by selecting the net more carefully: for example, one can select the net elements sequentially, requiring each successive element $\ket{\psi_{k_i}}$ to minimize $\Kshd(\ket{\psi_{k_i}})$ among states that do not belong to any previous ``ball''. With such a choice of net, one has $\Kshd(\ket{\psi_{k}}) > \Kshd(\ket{\psi_{k_i}}) > \Knet^{1-\eps}(\ket{\psi_k})$.
\end{enumerate}
\paragraph{Shadow complexity is approximately upper bounded by $\Knet^{\eps}$.}
For simplicity, consider the case $\eps = 0$. Let $(C,b)$ be in the support of $\ShadowGen\bigl(\ket{\psi}^{\otimes t}\bigr)$. The number of copies $t$ is not important when $\eps = 0$, although it matters otherwise. Then
    \begin{equation*}
        \K(C, b)
        \leq
        \Knet^0(\ket{\psi})
        +
        \log \Bigl(\frac{1}{p_C(b)}\Bigr)
        +
        t \cdot \gamma_m \,,
    \end{equation*} where $\gamma_m$ is the maximum description size of one of the circuits sampled by each of the $t$ rounds of shadow tomography. 
    To see this, describe the string $(C, b)$ as follows. Let $L$ be the list of pairs $(C',b')$ in the support of $\ShadowGen\bigl(\ket{\psi}^{\otimes t}\bigr)$, ordered in descending order of probability. The description of $(C,b)$ consists of the description of the state $\ket{\psi}$, which takes $\Knet^0(\ket{\psi})$ bits, together with the index of $(C,b)$ in the list $L$. This index takes at most $\log \Bigl(\frac{1}{p_C(b)}\Bigr) + t \gamma_m$ bits to specify, since the probability of sampling $(C,b)$ from $\ShadowGen\bigl(\ket{\psi}^{\otimes t}\bigr)$ is precisely $p_C(b)\cdot 2^{-t\gamma_m}$. Rearranging the inequality gives
    \begin{equation*}
        \Kshd(\ket{\psi}) \leq \Knet^0(\ket{\psi}) \,.
    \end{equation*}
    Since this holds for all $(C,b)$, it immediately implies $\Kshd(\ket{\psi}) \leq \Knet^0(\ket{\psi})$. The argument for nonzero $\eps$ requires a bit more care, as well as a constraint such as $\eps \cdot t < \frac{1}{3}$.

We now state and prove the lower and upper bounds formally.

\begin{lemma}\label[lemma]{lem:KL-lower-bound}
    Let $\{\mathcal D_k\}_{k \in \{0,1\}^n}$ be a family of distributions. Suppose there is a corresponding family of pairwise disjoint sets $\{S_k\}_{k \in \{0,1\}^n}$ and a parameter $a \in \mathbb R^+$ such that $\Pr_{x \sim \mathcal D_k}[x \notin S_k]\leq a$ for every $k$. If $a < 1 - 2^{-n}$, then for every distribution $\mathcal D$,
    \begin{align*}
        \max_{k} D_{\mathrm{KL}}(\mathcal D_k \| \mathcal D) \geq (1-a)n - h(a),
    \end{align*}
    where $h(a) = -a \log a - (1-a) \log (1-a)$ denotes the binary entropy function.
\end{lemma}
\begin{proof}
Let $K$ be uniformly distributed over $\{0,1\}^n$, and sample
$X\sim \mathcal{D}_K$ conditioned on $K$. Let
\begin{equation*}
    \mathcal{D}_{\mathrm{mix},n}
    :=
    2^{-n}\sum_{k\in\{0,1\}^n}\mathcal{D}_k
\end{equation*}
be the marginal distribution of $X$.

Let $p_k$ be the probability mass function of $\mathcal D_k$, let
$p_{\mathrm{mix}} = 2^{-n}\sum_k p_k$ be the probability mass function of
$\mathcal{D}_{\mathrm{mix},n}$, and let $q$ be the probability mass function of
$\mathcal D$. We will show, for any distribution $\mathcal D$, that the average
KL divergence decomposes into an information term and a mixture-divergence term.

First, the joint distribution of $(K,X)$ is
\begin{equation*}
    \Pr[K=k,X=x]=2^{-n}p_k(x),
\end{equation*}
and the product of its marginals is
\begin{equation*}
    \Pr[K=k]\Pr[X=x]=2^{-n}p_{\mathrm{mix}}(x).
\end{equation*}
Therefore,
\begin{align*}
    I(K;X)
    & =
    D_{\mathrm{KL}}(P_{KX}\|P_KP_X) \\
    & =
    2^{-n}\sum_{k\in\{0,1\}^n}\sum_x
    p_k(x)
    \log \Bigl(\frac{p_k(x)}{p_{\mathrm{mix}}(x)}\Bigr).
\end{align*}
Second, using $p_{\mathrm{mix}}(x)=2^{-n}\sum_k p_k(x)$, we can rewrite
$D_{\mathrm{KL}}(\mathcal{D}_{\mathrm{mix},n}\|\mathcal D)$ as
\begin{align*}
    D_{\mathrm{KL}}(\mathcal{D}_{\mathrm{mix},n}\|\mathcal D)
    & = \sum_x p_{\mathrm{mix}}(x)
    \log \Bigl(\frac{p_{\mathrm{mix}}(x)}{q(x)}\Bigr) \\
    & = 2^{-n}\sum_{k\in\{0,1\}^n}\sum_x
    p_k(x)
    \log \Bigl(\frac{p_{\mathrm{mix}}(x)}{q(x)}\Bigr).
\end{align*}
Adding the two displayed identities gives
\begin{align*}
    & I(K;X) +
    D_{\mathrm{KL}}(\mathcal{D}_{\mathrm{mix},n}\|\mathcal D) \\
    =\, & 2^{-n}\sum_{k\in\{0,1\}^n}\sum_x p_k(x)
    \Bigl(\log \Bigl(\frac{p_k(x)}{p_{\mathrm{mix}}(x)}\Bigr)
        + \log \Bigl(\frac{p_{\mathrm{mix}}(x)}{q(x)}\Bigr) \Bigr) \\
    =\, & 2^{-n}\sum_{k\in\{0,1\}^n}\sum_x p_k(x)
    \log \Bigl(\frac{p_k(x)}{q(x)}\Bigr) \\
    =\, & 2^{-n}\sum_{k\in\{0,1\}^n}
    D_{\mathrm{KL}}(\mathcal D_k\|\mathcal D).
\end{align*}
Rearranging proves the desired decomposition:
\begin{equation*}
    2^{-n}\sum_{k\in\{0,1\}^n}
    D_{\mathrm{KL}}(\mathcal D_k\|\mathcal D)
    =
    I(K;X)+D_{\mathrm{KL}}(\mathcal{D}_{\mathrm{mix},n}\|\mathcal D).
\end{equation*}
Since relative entropy is nonnegative, this implies
\begin{equation*}
    2^{-n}\sum_{k\in\{0,1\}^n}
    D_{\mathrm{KL}}(\mathcal{D}_k\|\mathcal{D})
    \ge I(K;X).
\end{equation*}
Therefore,
\begin{equation*}
    \max_{k\in\{0,1\}^n}
    D_{\mathrm{KL}}(\mathcal{D}_k\|\mathcal{D})
    \ge I(K;X).
\end{equation*}

It remains to lower bound $I(K;X)$. Since the sets
$\{S_k\}_{k\in\{0,1\}^n}$ are pairwise disjoint, we can define an estimator
$\widehat K=\widehat K(X)$ as follows: if $X\in S_j$ for some
$j\in\{0,1\}^n$, output $\widehat K=j$; if
$X\notin \bigcup_{j\in\{0,1\}^n} S_j$, output an arbitrary element of
$\{0,1\}^n$. Then, conditioned on $K=k$, the estimator is correct whenever
$X\in S_k$. Hence, for every $k\in\{0,1\}^n$,
\begin{equation*}
    \Pr[\widehat K\neq K\mid K=k]\le a.
\end{equation*}
Therefore,
\begin{equation*}
    P_e \coloneq \Pr[\widehat K\neq K]\le a.
\end{equation*}

By Fano's inequality,
\begin{equation*}
    H(K\mid X)
    \le h(P_e)+P_e\log(2^n-1).
\end{equation*}
Since the function
$p\mapsto h(p)+p\log(2^n-1)$
is increasing on $[0,1-2^{-n}]$, we get
\begin{equation*}
    H(K\mid X)
    \le h(a)+ a\log(2^n-1).
\end{equation*}
Therefore,
\begin{equation*}
    I(K;X)
    =
    H(K)-H(K\mid X)
    \ge
    \log 2^n-h(a)-a\log(2^n-1).
\end{equation*}
Combining this with the earlier inequality gives
\begin{equation*}
    \max_{k\in\{0,1\}^n}
    D_{\mathrm{KL}}(\mathcal{D}_k\|\mathcal{D})
    \ge
    \log 2^n-h(a)-a\log(2^n-1) \geq (1-a)n - h(a).
\end{equation*}
This proves the main bound.
\end{proof}

\begin{lemma}[States with low shadow complexity have low KL divergence]\label[lemma]{lem:KL-and-K}
    Let $\eps > 0$ be 
    a constant
    such that
    $\eps < 1/3$.
    There exists a constant $C > 0$ such that for any
    samplable distribution of
    states
    $\{\set{\ket{\psi_k}}_{k \in \blt^{n(\lambda)}}: \lambda\in \mathbb{N}\}$ over $N(\lambda)$ qubits and $\delta \geq \Omega(\log n(\lambda))$,
    for every
    $t \geq Cn(\lambda)$ and every $k \in \{0,1\}^{n(\lambda)}$, we have
    \begin{align*}
        \Knet^{1-\eps} (\ket{\psi_k}) \leq D_{\mathrm{KL}}(\mathcal D_k \| \mathcal D_{\mathrm{mix},n}) + \delta,
    \end{align*}
    where $\mathcal D_k = \ShadowGen\bigl(\ket{\psi_k}^{\otimes t}\bigr)$, and $\mathcal D_{\mathrm{mix},n} = \frac{1}{2^n} \sum_{k \in \{0,1\}^n} \mathcal D_k$.
\end{lemma}
\begin{proof}
For each $k$, write
\begin{equation*}
    d(k) \coloneqq D_{\mathrm{KL}}(\mathcal{D}_k \| \mathcal D_{\mathrm{mix},n}).
\end{equation*}
We first construct a greedy list of representative indices. Among all remaining
indices, choose one minimizing $d(k)$\footnote{More precisely, we can estimate the KL divergence to $2^{-n}$ precision and pick an index with minimal estimated KL divergence}. If several indices minimize $d(k)$, choose the lexicographically first one. Call the first chosen index $k_1$, and delete every index $k$ such that $\abs{\braket{\psi_{k_1}|\psi_k}}^2 \geq \eps$.
Then choose $k_2$ in the same way from the remaining indices, delete all indices
whose states have overlap at least $\eps$ with $\ket{\psi_{k_2}}$, and continue
until no indices remain. Denote the resulting list by $k_1,\dots,k_M$.

This greedy construction has three simple properties. First, the selected states
are pairwise separated:
\begin{equation*}
    \abs{\braket{\psi_{k_i}|\psi_{k_j}}}^2 < \eps
    \qquad
    \text{for all } i\neq j.
\end{equation*}
Indeed, once $k_i$ is selected, every index whose state has overlap at least
$\eps$ with $\ket{\psi_{k_i}}$ is deleted and therefore cannot be selected later.
Second, the list is computable from the state family. Hence $\ket{\psi_{k_i}}$
can be described by giving the state family and the index $i$ in the list, so
\begin{equation*}
    \Knet^0(\ket{\psi_{k_i}}) \leq \log i + O(\log n)
    \qquad
    \text{for all } i\in[M].
\end{equation*}
Third, at every step, the chosen index has minimum $d(\cdot)$ among the indices
that have not yet been deleted.

Now suppose, toward a contradiction, that there exists an index $k$ such that
\begin{equation*}
    \Knet^{1-\eps}(\ket{\psi_k}) > d(k)+\delta.
\end{equation*}
Let
\begin{equation*}
    r \coloneqq \Knet^{1-\eps}(\ket{\psi_k}).
\end{equation*}
Then $d(k)<r-\delta$. We claim that the greedy procedure must select at least
$2^{r-O(\log n)}$ representatives before the index $k$ is deleted. To see this,
suppose instead that $k$ is deleted at some step $i<2^{r-O(\log n)}$. Then, by
the deletion rule, $\abs{\braket{\psi_{k_i}|\psi_k}}^2 \geq \eps.$
But the selected representative $\ket{\psi_{k_i}}$ has exact $\Knet^0$ complexity
at most
\begin{equation*}
    \Knet^0(\ket{\psi_{k_i}}) \leq \log i + O(\log n) < r,
\end{equation*}
after choosing the implicit constant in $2^{r-O(\log n)}$ large enough. This
would give a description of a state with overlap at least $\eps$ with
$\ket{\psi_k}$ using fewer than $r$ bits, contradicting the definition of
$r=\Knet^{1-\eps}(\ket{\psi_k})$.

Consequently, fix a sufficiently large constant $c$ and set $L \coloneqq \bigl\lfloor 2^{r-c\log n}\bigr\rfloor$.
Then, for every $i\leq L$, the index $k$ is still present when $k_i$ is selected. Since $k_i$ minimizes
$d(\cdot)$ among all remaining indices, we have
\begin{equation*}
    d(k_i) \leq d(k) < r-\delta
    \qquad
    \text{for every } i\leq L.
\end{equation*}
Thus the first $L$ selected states are pairwise separated, and each of their
shadow distributions has KL divergence less than $r-\delta$ from
$\mathcal D_{\mathrm{mix},n}$.

We now use classical shadows to show that the distributions
$\mathcal D_{k_1},\dots,\mathcal D_{k_L}$ are almost disjoint. For a shadow string
$(C,b)$, put $(C,b)$ in $S_i$ if its estimated overlap with
$\ket{\psi_{k_i}}$ is greater than $2/3$, while its estimated overlap with every
$\ket{\psi_{k_j}}$ for $j\neq i$ is less than $1/3$. The sets $S_i$ are
disjoint by definition. Moreover, since the true overlap of
$\ket{\psi_{k_i}}$ with itself is $1$, and its true overlap with every other
selected state is less than $\eps<1/3$, \Cref{thm:shadow} implies that, for
sufficiently large $t=Cn$ for some constant $C$,
\begin{equation*}
    \Pr_{(C,b)\sim \mathcal D_{k_i}}[(C,b)\in S_i] \geq 1-2^{-n}
    \qquad
    \text{for every } i\leq L.
\end{equation*}

We can therefore apply the immediate $L$-ary version of~\Cref{lem:KL-lower-bound} to the
distributions $\mathcal D_{k_1},\dots,\mathcal D_{k_L}$, the disjoint sets
$S_1,\dots,S_L$, the error parameter $a=2^{-n}$, and the reference distribution
$\mathcal D_{\mathrm{mix},n}$. This gives
\begin{align*}
    \max_{i\leq L}D_{\mathrm{KL}}(\mathcal D_{k_i}\|\mathcal D_{\mathrm{mix},n})
    &\geq
    (1-2^{-n})\log L - h(2^{-n}) \\
    &=
    (1-2^{-n})\bigl(r-O(\log n)\bigr)-h(2^{-n}) \\
    &>
    r-\delta,
\end{align*}
where the last inequality holds once $\delta$ dominates the $O(\log n)$ loss.
This contradicts the upper bound $d(k_i)<r-\delta$ for every $i\leq L$.
\end{proof}

\begin{lemma}[States with low shadow complexity have low $\Knet^{1-\varepsilon}$]\label[lemma]{lem:low-shadow-and-K}
\label{lem:coding-shadow-median}
    Let $\eps > 0$ be a constant such that $\eps < 1/3$.
    There exists a constant $C > 0$ such that, for any samplable distribution of states
    $\{\set{\ket{\psi_k}}_{k \in \blt^{n(\lambda)}}: \lambda\in \mathbb{N}\}$ over $N(\lambda)$ qubits and any $\delta \geq \Omega(\log n(\lambda))$,
for every
    $t \geq Cn(\lambda)$
we have 
\begin{equation*}
            \Pr_{k \sim \blt^{n(\lambda)}}\bigl[\Knet^{1-\eps}(\ket{\psi_k}) \leq \Kshd(\ket{\psi_k}) + \delta\bigr] \geq 1 - 2^{-\delta + O(\log n(\lambda))}.
    \end{equation*}
\end{lemma}
\begin{proof}
    The claim follows directly from~\Cref{lem:KL-and-K} and~\Cref{thm:compression-gain-kl-divergence}.
\end{proof}

\begin{lemma}\label[lemma]{lem:H-upper-bound-K}
    $\Hbar(\ket{\psi}) \leq \Knet^{1-\eps}(\ket{\psi})-\log(\eps)$.
\end{lemma}
\begin{proof}
    By definition, there is a state $\ket{\psi'}$ such that $\Knet^{0}(\ket{\psi'}) = \Knet^{1-\eps}(\ket{\psi})$ and $\abs{\braket{\psi|\psi'}}^2 \geq \eps$. Since $\Knet^{0}(\ket{\psi'}) = \Knet^{1-\eps}(\ket{\psi})$, we have $\bra{\psi'}\mu\ket{\psi'} \geq 2^{-\Knet^{1-\eps}(\ket{\psi})}$ and $\bra{\psi}\mu\ket{\psi} \geq \eps 2^{-\Knet^{1-\eps}(\ket{\psi})}$. Consequently, $\Hbar(\ket{\psi}) \leq \Knet^{1-\eps}(\ket{\psi})-\log(\eps)$.
\end{proof}

Choosing $\eps$ to be an inverse constant, considering $\delta = \omega(\log(n))$, and combining the previous two lemmas gives the following corollary.

\begin{corollary}\label[corollary]{cor:high-H-to-high-shadow}
    There exists a constant $C > 0$ such that, for any samplable distribution of states
    $\{\set{\ket{\psi_k}}_{k \in \blt^{n(\lambda)}}: \lambda\in \mathbb{N}\}$ over $N(\lambda)$ qubits,
    for every
    $t \geq Cn(\lambda)$
    for all $\delta(n) = \omega(\log(n))$, there exists a $\cS_\delta \subset \bit^{n(\lambda)}$ such that for all $k \not \in \cS_\delta$
\begin{equation*}
        \Hbar(\ket{\psi_k})
        \leq
        \Kshd(\ket{\psi_k})
        + \delta -
        O(\log n(\lambda)),
    \end{equation*}
    and 
    \begin{equation*}
        \Pr_{k \sim U_n}[k \in \cS_\delta] \leq \negl(n).
    \end{equation*}
\end{corollary} 

\begin{lemma}[Low $\Knet^0$ complexity states have small shadow complexity]\label[lemma]{lem:low-K-to-low-shadow}
For every $n$-qubit state $\ket{\psi}$ and every $t(n)=\poly(n)$, we have
\begin{equation*}
    \Kshd(\ket{\psi}) \leq \Knet^0(\ket{\psi}) + O(\log n)
\end{equation*}
\end{lemma}
\begin{proof}
    Let $\mathcal D_\psi=\ShadowGen\bigl(\ket{\psi}^{\otimes t}\bigr)$. We show that
    \begin{equation*}
        G(\mathcal D_\psi) \leq \Knet^0(\ket{\psi})+O(\log n).
    \end{equation*}
    Let $(C,b)$ be any classical shadow. Given a shortest $\Knet^0$ description of
    $\ket{\psi}$, one can compute the distribution $\mathcal D_\psi$. Thus, to
    output $(C,b)$, it suffices to concatenate this description of $\ket{\psi}$
    with a shortest description of $(C,b)$ conditioned on $\mathcal D_\psi$,
    together with a self-delimiting description of the relevant lengths. Hence
    \begin{equation*}
        K(C,b)
        \leq
        K(C,b\mid \mathcal D_\psi)+\Knet^0(\ket{\psi})+O(\log n).
    \end{equation*}
    Rearranging gives, for every $(C,b)$,
    \begin{equation*}
        K(C,b)-K(C,b\mid \mathcal D_\psi)
        \leq
        \Knet^0(\ket{\psi})+O(\log n).
    \end{equation*}
    Taking the expectation over $(C,b)\gets \mathcal D_\psi$ and using
    \Cref{def:compress-gain} and the definition of $\Kshd$ gives
    \begin{equation*}
        \Kshd(\ket{\psi})
        =
        G(\mathcal D_\psi)
        \leq
        \Knet^0(\ket{\psi})+O(\log n),
    \end{equation*}
    as claimed.
\end{proof}

 \section{Equivalence of \texorpdfstring{$\GapK\Hbar$}{GapKH} Hardness and \texorpdfstring{$\EFI$}{EFI}}\label{sec:5-equivalence} 

This section is devoted to proving the following theorem.

\begin{theorem}\label{thm:main}
    Infinitely-often $\EFI$ exist if and only if there exists an efficiently samplable uniform quantum state family $\ket{\psi_k}$, and polynomially computable functions $r(\cdot)$ and $\Delta = \omega(\log(n))$ such that $\GapK\Hbar(r, r+\Delta)$ is infinitely-often weakly hard over $\{\ket{\psi_k}\}$, and the promise is satisfied on all but a negligible fraction of $k$'s.
\end{theorem}

\paragraph{Preliminary discussion.}
Before we prove it, we start with a deeper discussion of how this result differs from the central theorem of \cite{DBLP:journals/eccc/CavalarCCGHJ025}, beyond what we were able to give in the introduction. The results differ in five ways\footnote{The last of these differences is only a difference in the statement of the theorem rather than a difference between the kind of hardness that $\EFI$ characterizes.}, which collectively make them incomparable. With the exception of the characterization only applying to infinitely-often EFI, these changes neither strengthen nor weaken the previous result. Instead they expand the set of meta-complexity problems whose hardness is equivalent to the existence of $\EFI$. When the requirements over families are loosened, this morally strengthens the case for $\EFI$ and increases the strength of the algorithmic implications of $\EFI$ not existing. When the requirements over families are tightened, this morally strengthens the case that even more restricted meta-complexity problems are hard and makes it easier to rule out the existence of $\EFI$ (since it suffices to rule out hardness over a smaller set of families). We discuss this dynamic further in \cref{rem:tradeoffs}. The differences are as follows:

\begin{enumerate}
    \item In \cite{DBLP:journals/eccc/CavalarCCGHJ025} the characterization is framed as EFI exist if and only if $\GapH$ is hard. While it is not explicitly stated in their work, their proof can be straightforwardly adapted to give i.o.-EFI exist if and only if $\GapH$ is i.o.-hard. In our work we are only able to give this second kind of characterization.
    \item In \cite{DBLP:journals/eccc/CavalarCCGHJ025} the state family $\ket{\psi_k}$ was non-uniformly samplable, while our state family is required to be uniformly samplable. This makes our model more realistic and is a stricter requirement for families to satisfy.
    \item In \cite{DBLP:journals/eccc/CavalarCCGHJ025} they considered the problem $\GapH$, which asks one to distinguish between states with low or high $\Hbar$ complexity, while we consider the problem $\GapK\Hbar$, which asks one to distinguish between states with low $\Knet$ and high $\Hbar$. This is a stricter requirement for families to satisfy.
    \item In \cite{DBLP:journals/eccc/CavalarCCGHJ025} the state family was strongly hard to compute $\GapH$ over, while our state family is only required to be weakly hard to compute over. This is a looser requirement for families to satisfy.
    \item In 
    \cite{DBLP:journals/eccc/CavalarCCGHJ025}, 
    strong hardness of the state family directly implied that the promise was satisfied with all but negligible probability. In our result, this requirement of the state family needs to be explicitly called out in the theorem. While this final difference is only a difference between the statements of the results rather than a difference between the requirements of the state families, it is a fundamental difference between this result and previous results 
    \cite{ilango2021hardness, DBLP:conf/eurocrypt/CavalarGGH25}, which were able to characterize the existence of cryptography from the uniform weak hardness of distributions that may satisfy the promise only with probability $1/\poly$.
\end{enumerate}

This result makes significant progress on closing the fourth open question proposed in \cite{DBLP:journals/eccc/CavalarCCGHJ025} (giving a uniform almost-always characterization of the exact $\GapH$ problem considered in that paper would constitute a more complete closure), and provides a nice parallel to the non-uniformly strong and uniformly weak $\GapK$ characterizations of one-way puzzles from \cite{DBLP:conf/eurocrypt/CavalarGGH25}. This result does leave open the question of a characterization via strong uniform hardness (as is achieved for OWFs in \cite{ilango2021hardness}), but this would likely require a 1PRS combiner, which would in turn require much stronger $\OnePRS$ length extension or weak-to-strong boosting, both of which would require significant breakthroughs.

\begin{remark}\label[remark]{rem:tradeoffs}
Because these results are phrased as characterizations rather than
implications, it is difficult to have one be a formal strengthening of the
other. When results are phrased as implications $A \Rightarrow B$, proving
implications from weaker assumptions ($C \Rightarrow B$, where $C
\not\Rightarrow A$, but $A \Rightarrow C $) or to stronger results ($A
\Rightarrow D$, where $B \not\Rightarrow D$, but $D \Rightarrow B $) both
clearly serve as improvements. However, in the case of characterizations,
weakening the assumptions on one side of an equivalence strengthens one of
the implications while weakening the other.

Concretely, showing that OWFs are characterized by the hardness of a meta-complexity problem that is very strongly believed to be hard provides strong evidence that OWFs exist. While showing that OWFs are characterized by the hardness of an easier meta-complexity problem provides stronger evidence for the hardness of even comparatively easy meta-complexity problems.

Furthermore, hardness assumptions which characterize any given
cryptographic primitive are---by the fact that they all characterize the
same cryptographic primitive---equivalent. This means that any two
characterizations will typically consider problems that are in some ways
harder and in other ways easier because the hardness of the resulting
problems are ultimately equal.

The prototypical example of this is the
differences between \cite{liu2020one} and
\cite{ilango2021hardness}. They show respectively that the
hardness of time-bounded Kolmogorov complexity on the uniform distribution
and the hardness of a promise version of time-unbounded Kolmogorov
complexity on some sampleable distribution are both equivalent to the
existence of OWFs. The time-boundedness makes the problem from
\cite{liu2020one} easier. Restricting to the promise setting
makes the problem from \cite{ilango2021hardness} easier.
Allowing for hardness on any distribution makes the problem from
\cite{ilango2021hardness} harder. This makes the
hardness assumptions not obviously comparable, though we now know that
these two problems are equally hard since they can both be solved if and
only if one-way functions do not exist.
\end{remark}

\subsection{Existence of \texorpdfstring{$\EFI$}{} Implies \texorpdfstring{$\GapK\Hbar$}{} Hardness}

To prove the first direction, we rely on the following result of
\cite{DBLP:journals/eccc/CavalarCCGHJ025}, whose proof straightforwardly
specializes to the infinitely-often case.

\begin{lemma}[Corollary 5.1 of~\cite{DBLP:journals/eccc/CavalarCCGHJ025}\protect\footnotemark\footnotetext{
    In~\cite{DBLP:journals/eccc/CavalarCCGHJ025} the key and
    output lengths may depend on the advice.
    We can make the
    lengths independent of the advice
    by appending $\ket{z}$ to the output, 
    where $z$ is taken from extra bits of the key. Note that the length of $z$ depends on the advice,
    so as to make the resulting key and output lengths independent of it.}]\label[lemma]{lem:efi-1prs}
    If i.o.-$\EFI$ exists, then there are efficiently computable,
    polynomially bounded functions $N_0(\lambda)$, $\ell_0(\lambda)$, and
    $a(\lambda)$, a jointly uniform QPT algorithm $\Gen_0$, and classical
    advice strings $i^*_{\lambda}\in\{0,1\}^{a(\lambda)}$ such that
    \[
        \Gen_0(1^\lambda,i,x)=\ket{\phi^0_{i,x}}\in\H_{N_0(\lambda)}
        \qquad\text{for every }i\in\{0,1\}^{a(\lambda)}
        \text{ and }x\in\{0,1\}^{\ell_0(\lambda)}.
    \]
    With advice $i^*_{\lambda}$, this is a non-uniform i.o.-$\OnePRS$;
    moreover, $a(\lambda)=O(\log\lambda)$ and, writing
    $f_0(\lambda)=N_0(\lambda)-\ell_0(\lambda)$, we have
    $f_0(\lambda)=\Omega(\sqrt{N_0(\lambda)})$.
\end{lemma}

Importantly, the advice is used only for the pseudorandomness guarantee.  For
every advice string, the generator is uniform and has the same input and
output lengths.  We can therefore include the advice string in the key of a
uniformly samplable family and use the correct advice only in the security
analysis.

\begin{theorem}
    If i.o.-$\EFI$ exists, then there exist polynomials $N,n$, an efficient uniform state family $\set{\ket{\psi_k}}_{k}$ for $\lambda\in \mathbb{N}$ and $k \in \set{0,1}^{n(\lambda)}$, an efficiently computable $r(\lambda)$, and $\Delta(\lambda) = \omega(\log(\lambda))$ such that $\GapK\Hbar(r, r+\Delta)$ is single-copy i.o.-weakly hard, while the promise of $\GapK\Hbar$ fails with negligible probability over $k \sim U_n$.
\end{theorem}
\begin{proof}
    Assume that i.o.-$\EFI$ exists, and let $\Gen_0$, $N_0$, $\ell_0$,
    $a$, and $f_0$ be as in~\Cref{lem:efi-1prs}.  We first normalize the
    stretch so that it dominates $\log\lambda$.  Define
    \[
        \Gen(1^\lambda,i,x_1\|\cdots\|x_\lambda)
        =\bigotimes_{j=1}^{\lambda}\Gen_0(1^\lambda,i,x_j),
        \qquad x_j\in\{0,1\}^{\ell_0(\lambda)},
    \]
    and set
    \[
        N(\lambda)=\lambda N_0(\lambda),\qquad
        \ell(\lambda)=\lambda\ell_0(\lambda),\qquad
        f(\lambda)=N(\lambda)-\ell(\lambda)=\lambda f_0(\lambda).
    \]
    A standard hybrid over the $\lambda$ tensor factors, using the same
    advice $i^*_{\lambda}$, shows that $\Gen$
    with advice $i^*_{\lambda}$ remains an i.o.-$\OnePRS$: a distinguisher
    for the repeated construction with advantage $\varepsilon$ gives a
    single-factor distinguisher with advantage $\varepsilon/\lambda$, and
    \[
        \left(\frac{I}{2^{N_0(\lambda)}}\right)^{\otimes\lambda}
        =\frac{I}{2^{N(\lambda)}}.
    \]
    The latter is also the average of the Haar measure on $N(\lambda)$
    qubits.  Moreover,
    \[
        f(\lambda)=\Omega\bigl(\lambda\sqrt{N_0(\lambda)}\bigr)
        =\omega(\log\lambda).
    \]
    Here we use that $N_0(\lambda)\geq 1$.  The functions $N$, $\ell$, and
    $f$ are efficiently computable and polynomially bounded, and $\Gen$ is
    QPT.

    We set $n(\lambda)=N(\lambda)+1$ and
    \[
        h(\lambda)=\left\lfloor\frac{f(\lambda)}4\right\rfloor,
        \qquad r(\lambda)=N(\lambda)-3h(\lambda),
        \qquad \Delta(\lambda)=2h(\lambda).
    \]
    We define the following state family $\{\ket{\psi_k}\}_{k \in \set{0,1}^n}$:

    \begin{itemize}
    \item If $k=0\|i\|x\|y$, where $i\in\set{0,1}^{a(\lambda)}$,
    $x\in\set{0,1}^{\ell(\lambda)}$, and
    $y\in\set{0,1}^{f(\lambda)-a(\lambda)}$, set
    $\ket{\psi_{0,i,x,y}}=\Gen(1^\lambda,i,x)=\ket{\phi_{i,x}}$.
    \item If $k=1\|z$, where $z\in\set{0,1}^{N(\lambda)}$, set
    $\ket{\psi_{1,z}}=\ket{z}$.
    \end{itemize}
    Since $f(\lambda)=\omega(\log\lambda)$ and
    $a(\lambda)=O(\log\lambda)$, the first parsing is valid for all
    sufficiently large $\lambda$.  We define the family arbitrarily at the
    finitely many remaining parameters.

    \begin{claim}\label[claim]{clm:lowK}
        For all sufficiently large $\lambda$ and every $i,x,y$,
        $\Knet^0(\ket{\psi_{0,i,x,y}}) \leq r$.
    \end{claim}

    \begin{claim}\label[claim]{clm:highH}
    \[
        \Pr_{z\sim U_N}\bigl[\Hbar(\ket{\psi_{1,z}})
        \leq r+\Delta=N-h\bigr]\leq 2^{-h}
    \]
    \end{claim}

    \begin{proof}[Proof of \Cref{clm:lowK}]
        For any $i$, $x$, and $y$, a program generating
        $\ket{\psi_{0,i,x,y}}$ consists of fixed code for $\Gen$, a
        self-delimiting encoding of $\lambda$, the advice $i$, and the key
        $x$.  Therefore
        \[
            \Knet^0(\ket{\psi_{0,i,x,y}})
            \leq \ell+a+O(\log\lambda)
            =N-f+O(\log\lambda).
        \]
        Since $f-3h\geq f/4=\omega(\log\lambda)$, this is at most
        $N-3h=r$ for all sufficiently large $\lambda$.
    \end{proof}

    \begin{proof}[Proof of \Cref{clm:highH}]
        For the universal $N$-qubit semi-density matrix $\mu_N$, we have
        \[
            \sum_z\braket{z|\mu_N|z}=\Tr\mu_N\leq 1.
        \]
        Hence there are at most $2^{N-h}$ strings
        $z\in\set{0,1}^N$ satisfying
        $\braket{z|\mu_N|z}\geq 2^{-(N-h)}$, or equivalently satisfying
        $\Hbar(\ket z)\leq N-h$.  Thus the probability in the claim is at
        most $2^{-h}$, which is negligible because
        $h=\omega(\log\lambda)$.
    \end{proof}

    Less formally, \Cref{clm:highH} follows immediately from the fact that
    $\Hbar$ agrees with $\K$ on classical basis states such as $\ket{z}$ combined with Kraft's inequality.

    The two claims show that the promise fails on at most a
    $2^{-h-1}$ fraction of uniform keys.  It remains to prove weak hardness.
    Fix a QPT classifier $\mathcal A$, let $E_{\mathcal A}(\lambda)$ be its
    classification error on the family above, and define
    \[
        w(\lambda)=2^{-a(\lambda)},\qquad
        \alpha(\lambda)=\Pr_{x,\mathcal A}
        [\mathcal A(\ket{\phi_{i^*_{\lambda},x}})=1],\qquad
        \beta(\lambda)=\Pr_{z,\mathcal A}[\mathcal A(\ket z)=1].
    \]
    Both the Haar ensemble on $N$ qubits and the uniform computational-basis
    ensemble have average density matrix $I/2^N$.  Therefore, on the
    infinitely many parameters supplied by the i.o.-$\OnePRS$ guarantee,
    \[
        |\alpha(\lambda)-\beta(\lambda)|
        \leq \varepsilon_{\mathcal A}(\lambda)
    \]
    for a negligible function $\varepsilon_{\mathcal A}$.  The correct
    advice occurs with probability $w$ within the first branch, and all of
    those states are low.  All but a $2^{-h}$ fraction of the basis states in
    the second branch are high.  Consequently,
    \begin{align*}
        E_{\mathcal A}(\lambda)
        &\geq \frac{w}{2}(1-\alpha)
          +\frac12(\beta-2^{-h})\\
        &\geq \frac{w}{2}
          -\frac12\bigl(\varepsilon_{\mathcal A}+2^{-h}\bigr).
    \end{align*}
    Since $a(\lambda)=O(\log\lambda)$, $w(\lambda)$ is inverse polynomial,
    whereas $\varepsilon_{\mathcal A}+2^{-h}$ is negligible on that infinite
    set.  Thus $E_{\mathcal A}(\lambda)\geq w(\lambda)/4$ for infinitely
    many $\lambda$.  A single polynomial lower-bounds $w/4$ independently of
    $\mathcal A$, proving that $\GapK\Hbar(r,r+\Delta)$ is i.o.-weakly hard
    over the uniform family $\set{\ket{\psi_k}}_k$.

\end{proof}

We note that this direction also holds for the problem and techniques considered in \cite{DBLP:journals/eccc/CavalarCCGHJ025}, meaning that $\EFI$ implies that $\GapH$ is weakly hard over uniformly samplable keyed state families. The techniques and exact problem considered in \cite{DBLP:journals/eccc/CavalarCCGHJ025} are only incapable of proving the converse in the weak uniform hardness setting. However, our techniques and problem allow us to prove this direction as well, giving us a full characterization in this setting.

\subsection{\texorpdfstring{$\GapK\Hbar$}{GapKH} Hardness Implies \texorpdfstring{$\EFI$}{EFI}}

We first combine a few results from \cite{bostanci2024efficient} to show that the specific variant of weak EFI we will construct from the $\GapK\Hbar$ hardness implies strong EFIs.

\begin{definition}[Definitions 8.1 and 8.2 of \cite{bostanci2024efficient}]
    A commitment scheme $C_0,C_1$ outputting $\psi_b = C_b\ket{0...0}_\textsf{CR}$ with commit registers' state $\rho_b = \psi_b^{\mathsf{C}}$, is $\epsilon$-computationally hiding if:
    $$\forall \text{ NU-QPT } \cA_\lambda: |\Pr[\cA_\lambda(\rho_0) = 1] - \Pr[\cA_\lambda(\rho_1) = 1]| \leq \epsilon.$$
    It is $\delta$-statistically binding if for all non-uniform (and not necessarily efficient) algorithms $\cA_\lambda$:
$$F((\cA_\lambda \otimes I_\mathsf{C}) \psi_0,\psi_1) \leq \delta.$$
\end{definition}

We note first that by the monotonicity of fidelity under partial trace \cite[eq 3.177]{Wat18} that for any $A$, $F((A \otimes I_\mathsf{C}) \psi_0,\psi_1) \leq F(\rho_0,\rho_1)$. We note next that (by the Fuchs-van de Graaf inequality and the fact that $1-x/2 >\sqrt{1-x}$) that

    $$\TD(\rho_0,\rho_1) \geq 1-\delta^2/2 \geq \sqrt{1-\delta^2} \Rightarrow
    F(\rho_0,\rho_1) \leq \delta.$$

Consequently, showing that $\TD(\rho_0,\rho_1) \geq 1-\delta^2/2$ suffices to show that an EFI pair is statistically binding.

\begin{proposition}[Flavor Changing - Theorem 7 of~\cite{hhanHardnessDetectingSuperpositions2023} as synthesized in Proposition 8.4 of~\cite{bostanci2024efficient}]
   Let $\epsilon(\lambda)$ and $\delta(\lambda)$ be functions. If $\rho_0,\rho_1$ are an $\epsilon$-computationally hiding and $\delta$-statistically binding commitment scheme, then there exists a $\sqrt{\delta}$-statistically hiding and $\epsilon$-computationally binding commitment scheme.
\end{proposition}

\begin{lemma}[Corollary 8.6 of~\cite{bostanci2024efficient}]
   If there exists a polynomial $p(\cdot)$ and a commitment scheme $\rho_0,\rho_1$ that is $1-1/p(\lambda)$ computationally binding and $1/(2\lambda p(\lambda))$ computationally hiding, then standard/strong EFIs exist.
   
\end{lemma}

Combining this lemma with the flavor-changing result, our observation on trace distance, and the fact that statistical hiding implies computational hiding, we get that:

\begin{proposition}\label[proposition]{prop:weak-efi}
   If there exists a polynomial $p(\cdot)$ and a commitment scheme $\rho_0,\rho_1$ such that
   $$\TD(\rho_0,\rho_1) \geq 1 - 1/(32\lambda^4p(\lambda)^4),$$
   
   and
   $$\forall  \text{ QPT } \cA: |\Pr[\cA(\rho_0) = 1] - \Pr[\cA(\rho_1) = 1]| \leq 1- 1/p(\lambda),$$
   then standard/strong EFIs exist.
   
\end{proposition}

Their proof techniques straightforwardly specify to the io case, giving us that if for any QPT adversary $\cA$ there exists an infinite collection of $\lambda$'s for which the two inequalities above are satisfied then strong io-EFI exist.

Next we show that mixed states supported over states with high $\Hbar$ complexity are statistically far from mixed states supported over states with low $\Knet^0$ complexity.

\begin{lemma}[Complexity gap implies statistical farness]\label[lemma]{lem:complexity-gap-trace-distance}
    Let $\set{\ket{\psi_k}}_{k\in\set{0,1}^{n(\lambda)}}$ be a (not necessarily efficiently)
    samplable family of states, and let $\cK_0,\cK_1$ be 
    nonempty
    sets of keys such that $\Knet^0(\ket{\psi_k}) \leq r$ for all
    $k\in\cK_1$, and $\Hbar(\ket{\psi_k}) \geq r+\Delta$ for all
    $k\in\cK_0$.  Suppose $p_0:=\abs{\cK_0}/2^n\geq 1/q(\lambda)$
    for a polynomial $q$ and let $\rho'_b = \E_{k\in\cK_b}
    \ketbra{\psi_k}$.  Then $\TD(\rho'_0, \rho'_1) \geq
    1-2^{-\Delta/2 + O(\log \lambda)}$.
\end{lemma}
\begin{proof}
    Let
    \begin{equation*}
        \rho_{\mathrm{all}}:=2^{-n}\sum_{k\in\set{0,1}^n}\ketbra{\psi_k}{},
    \end{equation*}
    and let $N$ be the number
    of qubits of the states $\ket{\psi_k}$.
    By the
    definition of the universal semi-density matrix, there is a polynomial
    $s$ such that
    $\udm_N\geq \frac{1}{s(\lambda)}\rho_{\mathrm{all}},$
    since 
    the family of states $\set{\ket{\psi_k}}_{k\in\set{0,1}^{n}}$ is
    samplable.
Moreover, since $p_0\geq 1/q(\lambda)$, we have
    $ \rho'_0 \leq q(\lambda) \rho_{\mathrm{all}}.$

    We will now define a projector
    $\Pi$ such that
    $\Tr(\Pi\rho'_1)=1$ 
    and $\Tr(\Pi\rho'_0)$ is small. 
    This suffices to lower bound the trace distance between
    $\rho'_0$ and $\rho'_1$.

    Let $\Pi_1$ be the projector onto
    $\mathrm{span}\set{\ket{\psi_k}:k\in\cK_1}$. 
    Clearly, we have
    $\Tr(\Pi_1\rho'_1)=1$.
    By the Cauchy--Schwarz inequality, we have
    \begin{equation*}
        \Tr(\Pi_1\rho'_0)
        \leq\sqrt{\rank(\Pi_1)}\sqrt{\Tr\bigl((\rho'_0)^2\bigr)}.
    \end{equation*}
    It now suffices to bound the rank of $\Pi_1$
    and 
    the trace of $(\rho'_0)^2$ (also known as the purity of $\rho'_0$).

    \noindent\emph{Rank of $\Pi_1$.}
    Since $\Pi_1$ projects onto a space
    spanned by states
    that are exactly prepared
    by a program of length at most $r$, and there
    are fewer than $2^{r+1}$ such programs, we get that
    $\rank(\Pi_1)\leq 2^{r+1}$. 

    \noindent\emph{Purity of $\rho'_0$.}
    By definition of $\Hbar$,
    every $k\in\cK_0$ satisfies
    $\braket{\psi_k|\udm_N|\psi_k}\leq 2^{-(r+\Delta)}$. 
    Using $\rho'_0\geq0$
    and $q(\lambda)\rho_{\mathrm{all}} \geq \rho'_0$, we get
    \begin{align*}
        \Tr\bigl((\rho'_0)^2\bigr)
        &\leq q(\lambda)\Tr(\rho_{\mathrm{all}}\rho'_0)\\
        &=q(\lambda)\Tr\Bigl(\rho_{\mathrm{all}}\,\E_{k\in\cK_0}\ketbra{\psi_k}\Bigr)\\
        &=q(\lambda)\E_{k\in\cK_0}
            \braket{\psi_k|\rho_{\mathrm{all}}|\psi_k}\\
        &\leq s(\lambda)\,q(\lambda)\E_{k\in\cK_0}
            \braket{\psi_k|\udm_N|\psi_k}\\
        &\leq s(\lambda)\,q(\lambda)\,2^{-(r+\Delta)}.
    \end{align*}

    We now can combine the two bounds above to get
    \begin{equation*}
        \TD(\rho'_0,\rho'_1)
        \geq\Tr(\Pi_1\rho'_1)-\Tr(\Pi_1\rho'_0)
        \geq 1-\sqrt{2\,s(\lambda)\,q(\lambda)\,2^{-\Delta}}
        =1-2^{-\Delta/2+O(\log\lambda)},
    \end{equation*}
    since $s,q$ are polynomials.
\end{proof}

With \Cref{lem:complexity-gap-trace-distance} and \Cref{prop:weak-efi} we can now prove this subsection's main theorem.

 \begin{theorem}[$\GapK\Hbar$ hardness implies $\EFI$]\label{thm:GapK-Hbar-hardness-EFI}
    Assuming there exist polynomials $N,n$, an efficient state family $\{\ket{\psi_k}\} \in \cH_{N(\lambda)}$ for $k \in \set{0,1}^{n(\lambda)}$, efficiently computable $r(\lambda)$, and $\Delta(\lambda) = \omega(\log(\lambda))$ such that $\GapK\Hbar(r, r+\Delta)$ is single-copy i.o.-weakly hard, while satisfying the promise with probability $1 -\negl(\lambda)$, then i.o.-$\EFI$ exists.
\end{theorem}
\begin{proof}
    We define the following sets:

        $$\cK_1 := \cK_{\mathrm{low}} := \set{k:  \Knet^0(\ket{\psi_k}) \leq r},$$

        $$\cK_0 := \cK_{\mathrm{high}} := \set{k:  \Hbar(\ket{\psi_k}) \geq r+\Delta},$$

        $$\cB_{\mathrm{mid}} := \set{k: k \not \in \cK_{\mathrm{low}} \cup \cK_{\mathrm{high}}}.$$

    For each adversary $\cA$ we define its chance of error to be 

    $$\mathsf{err}_{\lambda}(\cA) = \Pr_{k \sim U_n,\cA}[k \in \cK_{\mathrm{low}} \text{ and } \cA(\ket{\psi_k})= 0] + \Pr_{k \sim U_n,\cA}[ k \in \cK_{\mathrm{high}} \text{ and } \cA(\ket{\psi_k})= 1].$$
    
    By the i.o.-weak $\GapK\Hbar(r, r+\Delta)$ hardness of the state
    family, we know that there exists some polynomial
    $q(\lambda)$\footnote{We will assume without loss of generality that
    $q(\lambda) \geq \lambda$. This is without loss of generality because
$r,\Delta,n,N$ and $q$ can all be polynomially rescaled so that
$q\geq\lambda$ without impacting security.

} such that for any QPT adversary
$\cA$ and infinitely many $\lambda$:

     $$ \mathsf{err}_{\lambda}(\cA) \geq 16/q(\lambda).$$

We define $$p_1 = p_{\mathrm{low}}(\lambda) = \Pr_{k \sim U_{n(\lambda)}} [k \in \cK_{\mathrm{low}}]$$ and $$p_0 = p_{\mathrm{high}}(\lambda) = \Pr_{k \sim U_{n(\lambda)}} [k \in \cK_{\mathrm{high}}].$$

\begin{claim}\label[claim]{clm:hard-low-state-high}
    For any i.o.-weak $\GapK\Hbar$-hard state family $\ket{\psi_k}$ and all QPT adversary $\cA$ there are infinitely many $\lambda$ satisfying $p_{\mathrm{low}}(\lambda) \geq 1 /q(\lambda)$, $p_{\mathrm{high}}(\lambda) \geq 1 /q(\lambda)$, and $\mathsf{err}_{\lambda}(\cA) \geq 1/q(\lambda)$.
\end{claim}
\begin{proof}[Proof of \Cref{clm:hard-low-state-high}]
    Suppose for contradiction that i.o.-$\EFI$ do not exist.  By
    \cite{chung2024central}, i.o.-$\OWP$ do not exist either, so
    \Cref{thm:owpuzz-shadow-estimation} gives a shadow-complexity estimator
    $\cE$.  We may choose its error probability to an arbitrarily small polynomial.  Moreover, its $O(\log n)$ additive
    precision is less than $\Delta/8$ for all sufficiently large $\lambda$.
    Hence, using \Cref{lem:low-K-to-low-shadow,cor:high-H-to-high-shadow},
    we can distinguish low keys from high keys, except when the estimator
    fails, when $k \in \cS_{\Delta/16}$, where $\cS_{\Delta/16}$ is the set of keys on which the $\Hbar$ complexity estimation fails as defined in~\cref{cor:high-H-to-high-shadow}, or when $k$ violates the promise.
    The last two events have negligible probability.

    In particular, by sampling polynomially many independent uniform keys,
    running $\cE$ on each key, and counting the fractions for which
    \begin{equation*}
        \cE(k) \leq r+\Delta/4
        \qquad\text{and}\qquad
        \cE(k) \geq r+3\Delta/4,
    \end{equation*}
    respectively, a QPT algorithm can obtain estimates
    $\widehat p_{\mathrm{low}}$ and $\widehat p_{\mathrm{high}}$ such that
    \begin{equation}\label{eq:alternative-proportion-estimates}
        \abs{\widehat p_b-p_b} \leq \frac{2}{q(\lambda)}
        \quad\text{for }b \in \set{\mathrm{low},\mathrm{high}}
    \end{equation}
    except with probability at most $1/q(\lambda)$. To achieve this we first
    choose the error of $\cE$ sufficiently small and then apply a Chernoff
    bound to the empirical estimates.  Notice also that
    \begin{equation*}
        p_{\mathrm{low}}(\lambda)+p_{\mathrm{high}}(\lambda)
        \geq 1-\negl(\lambda),
    \end{equation*}
    so, for all sufficiently large $\lambda$, both proportions cannot be
    small at the same time.

    Define a QPT adversary $\cA'$ as follows.  Before acting on its input
    state, it computes the two estimates above using fresh, independent
    keys.  It then proceeds according to the following rules:
    \begin{enumerate}
        \item If $\widehat p_{\mathrm{low}}<4/q(\lambda)$, output $0$
              (answer high).
        \item Otherwise, if
              $\widehat p_{\mathrm{high}}<4/q(\lambda)$, output $1$
              (answer low).
        \item Otherwise, output whatever $\cA$ outputs on the input state.
    \end{enumerate}
    Applying the weak hardness of $\GapK\Hbar$ to $\cA'$ gives infinitely
    many $\lambda$ for which
    \begin{equation}\label{eq:alternative-A-prime-hard}
        \mathsf{err}_{\lambda}(\cA') \geq \frac{16}{q(\lambda)}.
    \end{equation}
    Except on a finite set of $\lambda$'s, we may assume that all the
    estimator guarantees above hold.

    We claim that, at every such parameter,
    \begin{equation}\label{eq:alternative-both-sides-large}
        p_{\mathrm{low}}(\lambda),p_{\mathrm{high}}(\lambda)
        \geq \frac{2}{q(\lambda)}.
    \end{equation}
    Indeed, if $p_{\mathrm{low}}<2/q$, then whenever
    \eqref{eq:alternative-proportion-estimates} holds the first rule is
    taken, and $\cA'$ errs with probability exactly
    $p_{\mathrm{low}}$.  Including the probability of the estimating the probability with large error gives
    \begin{equation*}
        \mathsf{err}_{\lambda}(\cA')
        \leq p_{\mathrm{low}}+\frac{1}{q(\lambda)}
        < \frac{16}{q(\lambda)},
    \end{equation*}
    contradicting \eqref{eq:alternative-A-prime-hard}.  The same argument
    applies if $p_{\mathrm{high}}<2/q(\lambda)$: the promise guarantee ensures
    that the first rule is not taken, the second rule answers low, and its
    only promised errors occur on high keys.  This proves
    \eqref{eq:alternative-both-sides-large}.

    The same hard parameters also force $\cA$ itself to err.  Conditioned
    on \eqref{eq:alternative-both-sides-large}, a constant answer made
    by either of the first two rules contributes to the total error by at most
    \begin{equation*}
        \frac{2}{q(\lambda)}
        < \frac{8}{q(\lambda)},
    \end{equation*}
    while the third rule has error $\mathsf{err}_{\lambda}(\cA)$.
    Therefore, if $\mathsf{err}_{\lambda}(\cA)<8/q(\lambda)$, then, also
    accounting for the failure probability of the estimates,
    $\mathsf{err}_{\lambda}(\cA')<16/q(\lambda)$, again contradicting
    \eqref{eq:alternative-A-prime-hard}.  We have thus proved that, for
    infinitely many $\lambda$,
    \begin{equation}\label{eq:alternative-three-simultaneous-properties}
        \mathsf{err}_{\lambda}(\cA) \geq \frac{8}{q(\lambda)},
        \qquad
        p_{\mathrm{low}}(\lambda) \geq \frac{2}{q(\lambda)},
        \qquad
        p_{\mathrm{high}}(\lambda) \geq \frac{2}{q(\lambda)}.
    \end{equation}
    Thus all three quantities in
    \eqref{eq:alternative-three-simultaneous-properties} are at least
    $1/q(\lambda)$ on the same infinite set of parameters.  In particular,
    on that set $p_b\geq 1/q$ for both $b\in\set{0,1}$, simultaneously with
    the hardness guarantee for the fixed classifier $\cA$.
\end{proof}
    
    We assume for the sake of contradiction that i.o.-$\EFI$ do not exist.
    By the reduction in \cite{chung2024central} this implies the non-existence of
    i.o.-$\OWP$. This in turn (by \Cref{thm:owpuzz-shadow-estimation} and
    the fact that $\Delta/8 = \omega(\log(\lambda))$) implies the existence
    of a shadow complexity estimator $\mathcal E(k)$ such that for all
    sufficiently large $\lambda$

    $$\Pr_{k,\cE}[| \Kshd(\ket{\psi_k})- \cE(k)| \leq \Delta/8] \geq 1-1/q(\lambda)^{14}.$$

    By \Cref{lem:low-K-to-low-shadow} for all $k \in \cK_{\mathrm{low}}$, if $| \Kshd(\ket{\psi_k})- \cE(k)| \leq \Delta/8$, then $\cE(k) \leq r + \Delta/8 +O(\log(n)) \leq r + \Delta/4$. By \Cref{cor:high-H-to-high-shadow} for all $k \in \cK_{\mathrm{high}} / \cS_{\Delta/16}$, if $| \Kshd(\ket{\psi_k})- \cE(k)| \leq \Delta/8$, then $\cE(k) \geq r + 7\Delta/8 -\delta/16 + O(\log(n)) \geq r + 3\Delta/4$. 
    Consequently, when the shadow complexity estimator does well, it will distinguish between not only states with high and low shadow complexity but also high $\Hbar$ and low $\Knet^0$ complexity\footnote{Though it may fail on the members of $\cS_{\Delta/16}$ which can have high $\Hbar$ complexity but low shadow complexity. However, these make up only a negligible fraction of $k$.}. 
    Moreover, because (for the infinitely many $\lambda$'s of interest) both $\cK_b$'s make up a $1/q(\lambda)$ fraction of the family, the estimator fails only rarely on $k$'s sampled from either $\cK_b$. Specifically, for both $b$\

    $$\Pr_{k \sim \cK_b}[| \Kshd(\ket{\psi_k})- \cE(k)| > \Delta/8] \leq \frac{\Pr_{k \sim U_n}[| \Kshd(\ket{\psi_k})- \cE(k)| > \Delta/8]}{\Pr_{k \sim U_n}[k \in \cK_b]} \leq 1/q(\lambda)^{13}.$$

    Using this estimator and the hard samplable state family, we will construct a pair of statistically far, efficiently samplable distributions in which all but a negligible fraction of the weight of $\rho_1$ is given to $\ket{\psi_k}$ where $\Hbar(\ket{\psi_k}) \geq r+\Delta$, while all but a negligible fraction of the weight of $\rho_0$ is given to $\ket{\psi_k}$ where $\Knet^0(\ket{\psi_k}) \leq r$. $\rho_b$ corresponds to the mixed state output by running the algorithm below on $1^\lambda,b$ where $L(\lambda):=2\lambda q(\lambda)$.
    \begin{algorithm}[H]
    \caption{EFI candidate generator $\cF$}
    \label{alg:new-efi-candidate}
    \begin{algorithmic}[1]
        \State \textbf{Input:} $1^\lambda,b$
        \For{$i=1,\ldots,L(\lambda)$}
            \State Sample $k_i\sim U_{n(\lambda)}$ and compute
            $g_i\gets\cE(k_i)$.
            \If{$(b=1\text{ and }g_i\leq r+\Delta/4)$ or
            $(b=0\text{ and }g_i\geq r+3\Delta/4)$}
                \State \Return $\ket{\psi_{k_i}}$
            \EndIf
        \EndFor
        \State \Return the canonical fixed state $\ket{0^{N(\lambda)}}$.
    \end{algorithmic}
    \end{algorithm}

    To show that the states $\rho_0,\rho_1$ output by the above algorithm form a weak i.o.-$\EFI$ pair (thereby contradicting the assumption), by setting $p(\lambda) = 2q(\lambda)$ in \Cref{prop:weak-efi} it suffices to show that for all QPT adversaries $\cA$ and infinitely many $\lambda$:

    \begin{claim}[Statistical distance]\label[claim]{clm:stat}
        $$\TD(\rho_0,\rho_1) \geq 1 - 1/(512\lambda^4q(\lambda)^4)$$
        
    \end{claim}
    and
    \begin{claim}[Computational distance]\label[claim]{clm:comp} For QPT adversary $\cA$
        $$|\Pr[\cA(\rho_0) = 1] - \Pr[\cA(\rho_1) = 1]| \leq 1- 1/2q(\lambda).$$
    \end{claim}

    \begin{proof}[Proof of \Cref{clm:stat}]
    For a shadow complexity estimator $\cE$ which has a probability of , define the randomized acceptance tests
    \begin{equation*}
        T_1(k):=\mathbf{1}\!\left\{\cE(k)\leq r+\Delta/4\right\},
        \qquad
        T_0(k):=\mathbf{1}\!\left\{\cE(k)\geq r+3\Delta/4\right\}.
    \end{equation*}
    For both
    $b\in\set{0,1}$, define the false negative and false positive probabilities as follows.
    \begin{align}
        N_b&:=\Pr_{k\sim U_n,\cE}
        [k\in\cK_b\text{ and }T_b(k)=0]
        \leq q(\lambda)^{-12},
        \label{eq:new-sampler-false-negative}\\
        P_b&:=\Pr_{k\sim U_n,\cE}
        [k\notin\cK_b\text{ and }T_b(k)=1] 
        \leq q(\lambda)^{-12}.
        \label{eq:new-sampler-false-positive}
    \end{align}
     The first inequality is a weakening of the fact that $\cE$ will only have an error of more than $\Delta/8$ on $k$'s from either families with probability less than $q(\lambda)^{-13}$ and this is the only source of error. The second inequality follows from that same fact combined with the observation that the only sources of error are $\cE$ making a mistake and the negligible probability of selecting a $k \in \cB_{mid}$.
    
    We next show directly that $\rho_b$ is close to the ideal uniform
    mixture on $\cK_b$.  For a single round, write the probability of the estimator accepting $k$ and the total chance of accepting any $k$ as
    \begin{equation*}
        d_b(k):=\Pr_{\cE}[T_b(k)=1],
        \qquad
        t_b:=\Pr_{k\sim U_n,\cE}[T_b(k)=1]
        =p_b-N_b+P_b.
    \end{equation*}
    On every simultaneous hard parameter, $p_b\geq1/q$, and hence 
    \begin{equation}\label{eq:new-sampler-acceptance-mass}
        t_b\geq\frac{1}{q}-q^{-12}\geq\frac{1}{2q}.
    \end{equation}
    Consequently, the probability that the algorithm rejects in all $L=2\lambda q$ rounds
    at most
    \begin{equation}\label{eq:new-sampler-fallback}
        (1-t_b)^L\leq
        \left(1-\frac{1}{2q}\right)^{2\lambda q}
        \leq e^{-\lambda}.
    \end{equation}

    Conditioned on at least one acceptance, the first accepted key has
    distribution
    \begin{equation*}
        \nu_b(k)=\frac{2^{-n}d_b(k)}{t_b};
    \end{equation*}
    this follows because the rounds are independent and identically
    distributed.  Let $U_{\cK_b}$ denote the uniform distribution on
    $\cK_b$.  The unnormalized measures
    $\mu_b = 2^{-n}d_b(k)$ and $u_b = 2^{-n}\mathbf{1}\{k\in\cK_b\}$ have
    $\ell_1$ distance $N_b+P_b$ and respective total masses $s_b$ and
    $p_b$.  After normalizing them, the triangle inequality gives
    \begin{align}
        \TD(\nu_b,U_{\cK_b})
        &=\frac 12 \| \frac{\mu_b}{t_b} - \frac{u_b}{p_b} \| \nonumber\\
        &\leq \frac 12 \| \frac{\mu_b}{t_b} -\frac{u_b}{t_b} \| + \frac 12 \| \frac{u_b}{t_b} - \frac{u_b}{p_b} \| \nonumber\\
        & \leq \frac 1{2s_b} (N_b+P_b) + \frac 12 \abs{\frac{p_b}{t_b}-\frac{p_b}{p_b}} \nonumber\\
        &=\frac{(N_b+P_b)+\abs{t_b-p_b}}{2t_b}
        \leq\frac{N_b+P_b}{t_b}
        \leq 4q^{-11}.
        \label{eq:new-sampler-key-distance}
    \end{align}
    Define the ideal states
    \begin{equation*}
        \rho'_b:=\frac{1}{\abs{\cK_b}}
        \sum_{k\in\cK_b}\ketbra{\psi_k}{}.
    \end{equation*}
    Mapping a classical key to $\ketbra{\psi_k}{}$ cannot increase
    distance.  Combining \eqref{eq:new-sampler-fallback} and
    \eqref{eq:new-sampler-key-distance} therefore yields for both $b\in\set{0,1}$
    \begin{equation}\label{eq:alternative-candidate-ideal-close}
        \TD(\rho_b,\rho'_b)
        \leq 4q(\lambda)^{-11}+e^{-\lambda} <  q(\lambda)^{-10} =: \eta(\lambda)
        .
    \end{equation}

By \Cref{lem:complexity-gap-trace-distance} we know
    \begin{equation*}
        \TD(\rho'_0,\rho'_1)
        \geq 1-2^{-\Delta/2+O(\log N)}=1-\negl(\lambda).
    \end{equation*}
    Hence, by the triangle inequality and $q(\lambda)\geq\lambda$,
    \begin{equation}\label{eq:alternative-statistical-distance}
        \TD(\rho_0,\rho_1)
        \geq 1-\negl(\lambda)-2\eta(\lambda)
        \geq 1-\frac{3}{q(\lambda)^{10}} \geq 1- 1/(512\lambda^4q(\lambda)^4).
    \end{equation}
    when $\lambda$ is large enough and $q(\lambda) \geq \lambda$.

\end{proof}

    \begin{proof}[Proof of \Cref{clm:comp}]
        By the i.o.-hardness of $\GapK\Hbar$ over $\set{\ket{\psi_k}}$ we know that for any QPT $\cA$ and infinitely many $\lambda$:

        $$\Pr_{k \sim U_n,\cA}[k \in \cK_{\mathrm{low}} \text{ and } \cA(\ket{\psi_k})= 0] + \Pr_{k \sim U_n,\cA}[ k \in \cK_{\mathrm{high}} \text{ and } \cA(\ket{\psi_k})= 1] \geq 1/q(\lambda).$$

        This (because we are only removing $k\in \cB_{\mathrm{mid}}$ which cannot cause errors, and $k \in \cS_{\Delta/16}$ which are selected with probability at most $\negl$) implies that

        $$\Pr_{\cA}[\cA(\rho_0')= 1] + \Pr_{\cA}[\cA(\rho_1')= 0] \geq 1/q(\lambda) - \negl.$$

        Moreover (since otherwise an $\cA'$ outputting $\cA(\rho_b)$ or $\cA(\rho_b) \oplus 1$ would violate the inequality above)

        $$\left|\Pr_{\cA}[\cA(\rho_0')= 1] - \Pr_{\cA}[\cA(\rho_1')= 1]\right| \leq 1- 1/q(\lambda).$$

        As we showed above $\TD(\rho_b,\rho_b') \leq 3q(\lambda)^{-8}$. Consequently, for any QPT $\cA$ and all $\lambda$ satisfying \Cref{clm:hard-low-state-high}:
        $$|\Pr[\cA(\rho_b) = 1] - \Pr[\cA(\rho_b') = 1]| \leq 3q(\lambda)^{-8}.$$

        Finally, by the triangle inequality, the distinguishing advantage between $\rho_0$ and $\rho_1$ is at most $1- 1/q(\lambda) + 2\cdot3q(\lambda)^{-8}$ and consequently:

        $$\left|\Pr_{\cA}[\cA(\rho_0)= 1] - \Pr_{\cA}[\cA(\rho_1)= 1]\right| \leq 1- 1/q(\lambda) + 6q(\lambda)^{-8} \leq 1- 1/(2q(\lambda)) = 1-1/p(\lambda). $$
    \end{proof}

    Therefore $\cF(1^\lambda,0),\cF(1^\lambda,1)$ form an i.o.-$\EFI$ pair, contradicting the assumption and proving the theorem.
\end{proof}

Here are two alternative ways of thinking about the structure of the proof
above. First, from the existence of an i.o.-hard $\GapK\Hbar$ state family we
have shown that either estimating the shadow complexity of $\ket{\psi_k}$ is
hard (in which case a distributional one-way puzzle and therefore $\EFI$s exist)
or the $\EFI$ candidate above is efficiently generable and must be an $\EFI$.
Second, if $\EFI$s do not exist, then we have shown that one can use the
non-existence of one-way puzzles to construct an algorithm for solving
$\GapK\Hbar$ when given $k$, and because that algorithm exists and $\EFI$s do
not, one can construct an algorithm solving $\GapK\Hbar$ even given just a
single copy of $\ket{\psi_k}$. This second interpretation highlights the
profound algorithmic power that can be derived from the non-existence of
$\EFI$s. If $\EFI$s do not exist, then one can not only solve problems using the
crypto-breakers for all the cryptosystems which imply $\EFI$s, but also compile
those solutions down into mixed states which can be distinguished using the
$\EFI$ breaker. This implies that there are problems which are solvable
(assuming the non-existence of $\EFI$) using only a single copy of a state, even
though the problem may not be known to be efficiently solvable (in the plain
model where we do not assume that $\EFI$ does not exist) even given access to a
classical algorithm which can generate as many copies of the state as needed.

\section*{AI Statement}

The mathematical results in this paper were obtained without the use of AI,
with the exception of proofchecking after the initial draft of the paper was written.
Claude Opus found a gap in an earlier version of the proof of \Cref{thm:GapK-Hbar-hardness-EFI},
which was then
corrected by the authors with the AI's suggestion.
This correction consists of adding and proving \Cref{clm:hard-low-state-high}.
The paper was entirely written by the authors, with the AI contributing
minor suggestions on presentation and style in a few places as asked by the authors.

\section*{Acknowledgements}

B. Cavalar
acknowledges 
support of
the UK Research and Innovation (UKRI)
through the EPSRC project
EP/Z534158/1 on 
\emph{``Integrated Approach to Computational Complexity: Structure, Self-Reference and Lower Bounds''}
and through
an EPSRC Postdoctoral Fellowship 
\emph{``Algorithmic Proofs of Algorithmic Impossibility''}
(grant ref.\! UKRI3441). Z. Ji and B. Chen are supported by National Key Research and Development Program of China
(Grant No.\ 2023YFA1009403) and National Natural Science Foundation of China (Grant
No.\ 12347104).
We also thank ITCS anonymous reviewers for comments that improved the paper.

\bibliographystyle{alpha}
\bibliography{abbrev3,refs}

\newpage

\appendix

\end{document}